\pdfoutput=1
\def\publicversion{}
\documentclass[letterpaper,twocolumn,10pt]{article}
\usepackage{silence}
\usepackage{usenix-2020-09}

\newif\ifpublish
\ifdefined\publicversion \publishtrue \else \publishfalse \fi

\usepackage{amsmath,amssymb,amsthm}
\usepackage{xspace}
\usepackage{graphicx}
\usepackage{booktabs}
\usepackage{array}
\usepackage{multirow}
\usepackage{enumitem}
\usepackage[most]{tcolorbox}
\usetikzlibrary{arrows.meta}
\usepackage[nameinlink,noabbrev]{cleveref}  %
\hypersetup{hidelinks}  %

\crefname{section}{Section}{Sections}
\Crefname{section}{Section}{Sections}
\crefname{figure}{Figure}{Figures}
\Crefname{figure}{Figure}{Figures}
\crefname{table}{Table}{Tables}
\Crefname{table}{Table}{Tables}

\newcommand{\pitch}{concert pitch\xspace}

\newcommand{\offkey}{off-key vote\xspace}
\newcommand{\sysexact}{\sysname-exact\xspace}      %
\newcommand{\sysdraft}{\sysname-draft\xspace}      %
\newcommand{\strawman}{SInfer\xspace}
\newcommand{\para}[1]{\noindent\textbf{#1.}~}
\newif\ifcompact
\compacttrue
\newcommand{\figw}{\columnwidth}   %
\ifcompact
  \newcommand{\paralooseness}{-1}
  \ifdefined\AddToHook \AddToHook{para/begin}{\looseness=\paralooseness\relax}\fi
  \AtBeginEnvironment{thebibliography}{\renewcommand{\paralooseness}{0}\tolerance=9999 \emergencystretch=3em }
  \renewcommand{\figw}{0.86\columnwidth}
  
  \makeatletter
  \renewcommand\section{\@startsection{section}{1}{\z@}{-2.0ex plus -.6ex minus -.2ex}{1.0ex plus .2ex}%
    {\reset@font\large\bf}}
  \renewcommand\subsection{\@startsection{subsection}{2}{\z@}{-1.6ex plus -.5ex minus -.2ex}{0.7ex plus .2ex}%
    {\normalfont\large\bfseries}}
  \makeatother
  \setlist{itemsep=0pt, parsep=0pt, topsep=2pt}
\fi

\newcounter{claim}

\crefname{claim}{Claim}{Claims}
\Crefname{claim}{Claim}{Claims}
\tcbset{highlight/.style={enhanced, breakable, colback=gray!10, frame hidden, boxrule=0pt,
      borderline west={2pt}{0pt}{black}, left=2mm, right=2mm, top=1mm, bottom=1mm}}
\newcommand{\claimpara}[2]{\para{#2}\label{#1}}

\crefname{lemma}{Lemma}{Lemmas}
\crefname{theorem}{Theorem}{Theorems}

\usepackage{pifont}
\newcommand{\yes}{\ding{51}}
\newcommand{\no}{X}

\appto\UrlBreaks{\do\-}

\ifpublish\newcommand{\sysname}{Canonifier\xspace}
\newcommand{\papertitle}{Canonifier: \mbox{Byzantine Fault-Tolerant}, Deterministic LLM Inference Across Heterogeneous GPUs}
\newcommand{\colexact}{\begin{tabular}[b]{@{}c@{}}\sysname-\\exact\end{tabular}}
\newcommand{\coldraft}{\begin{tabular}[b]{@{}c@{}}\sysname-\\draft\end{tabular}}

\graphicspath{{figures/}{figures/evaluation-public/}}
\crefname{appendix}{Appendix}{Appendices}
\Crefname{appendix}{Appendix}{Appendices}
\crefname{subappendix}{Appendix}{Appendices}
\Crefname{subappendix}{Appendix}{Appendices}
\crefname{subsubappendix}{Appendix}{Appendices}
\Crefname{subsubappendix}{Appendix}{Appendices}
\else\input{names-submission}\fi

\title{\papertitle}
\ifpublish
\author{
{\rm Alberto Sonnino}\\
Mysten Labs and University College London (UCL)
\and
{\rm Lefteris Kokoris-Kogias}\\
Mysten Labs
}
\else
\author{Anonymous Authors}
\fi
\date{}

\begin{document}
\maketitle

\begin{abstract}
    Users, agents, and third parties increasingly act on LLM output, yet they cannot check that it is
    what the model computes. Byzantine fault-tolerant (BFT) replication lets independent providers vouch for a
    computation, assuming that correct replicas return the same result. However, GPUs of different types compute
    different bits for the same request. We present \sysname, a BFT inference system in which providers with
    different GPUs serve LLM sessions and certify every step. \sysname makes providers agree on a specification of
    inference rather than on an implementation. This specification is a canonical function built on exact integer
    arithmetic that GPUs accelerate. GPUs of multiple vendors compute it bit for bit, and it changes no answer on
    the dense models we evaluate. \sysname then introduces verified generation, a protocol in which $f+1$
    matching statements certify each step's output and state without running consensus. No party can steer the
    sampling of a step. Finally, \sysname keeps latency low by separating generation from verification: one provider generates and the others only check its output. That provider can implement the canonical function by drafting tokens with a stock engine and checking them on a second GPU. Exactness costs mostly GPUs. After a session's first step, drafting keeps request-to-certificate latency at 1.11--1.24$\times$ stock
    vLLM's on Llama-3.1-8B, from 8k to 128k tokens. Offline, exact execution on one H100 delivers
    3.8--6.5$\times$ fewer tokens per GPU than stock vLLM.
\end{abstract}

\section{Introduction}\label{sec:intro}

LLM output increasingly drives actions that users and third parties rely on: agents invoke tools, modify codebases,
and execute financial transactions on behalf of users. For example, decentralized
prediction markets already settle contracts on AI model verdicts that every market participant must be able to
verify~\cite{redman2026delphi,christopher2026missing}. Similarly, Google's Agent Payments Protocol issues signed
mandates to agents and records a non-repudiable audit trail of user authorizations~\cite{google2025ap2}. The EU
AI Act mandates automatic event logging in high-risk AI systems for traceability~\cite{eu2024aiact}. Such records
show what was authorized or logged, but not whether the recorded output is what the intended model computes. The
parties that rely on an LLM's output need evidence that the output is
what a specified model produces on the client's input, and that nobody steered the model's random choices. They
must also be able to hold a provider accountable if it vouches for a wrong output.

The established way to obtain such evidence without trusting any single provider is Byzantine fault-tolerant (BFT)
replication. Several independent providers execute the same request, and if at most $f$ of them are Byzantine,
$f+1$ matching signed responses prove that a correct provider vouches for the result. Unfortunately, this argument
assumes that correct replicas return the same result, and LLM inference violates this assumption. GPUs compute
with floating-point arithmetic, whose result depends on the order of the operations. Different GPU types return
different bits for the same request, and even a single GPU does so when it batches requests differently. Requiring
every provider to deploy identical hardware is no answer either. Anyone who checks an output would then need the
providers' GPU type and exact software setup. Identical replicas also share their bugs and their upgrades. This is
the very monoculture that replicated systems are meant to avoid~\cite{rodrigues2001base,forrest1997diverse,tor2018diversity}.
Nor could a provider move to new GPUs on its own. Finally, a given GPU type is frequently out of capacity in a cloud
region~\cite{gcp_gpu_availability,mao2025skyserve}. Meanwhile, the heterogeneous and spare capacity that serving
systems increasingly exploit goes unused~\cite{weng2022mlaas,miao2024spotserve,mei2025helix}.

Existing systems that make inference reproducible or verifiable each give up a property that replication needs.
Deterministic engines such as vLLM batch-invariant, SGLang deterministic, and
LLM-42~\cite{vllm2026batchinvariance,sglang2025deterministic,gond2026llm42} reproduce their output only when every
replica runs the same GPU type in the same configuration. EigenAI similarly restricts re-execution to a single
declared hardware architecture~\cite{alves2026eigenai}. Gensyn's Reproducible Execution Environment
(REE)~\cite{ortega2026ree} agrees across GPU types, but either loses most of a GPU's speed or quantizes the model
and changes its answers. Finally, tolerance-based schemes such as TAO and TOPLOC~\cite{yao2025tao,ong2025toploc}
retain stock engines and accept any output within a numerical threshold. This lets a Byzantine provider choose
among the accepted outputs.

We introduce \sysname, a BFT inference system in which independent providers with different GPUs serve LLMs
and certify every step of a session with evidence that any third party can check. To achieve this goal,
\sysname must address four key challenges. First, providers with different GPUs must compute the same output, bit
for bit, without giving up the hardware acceleration that makes inference practical and without changing the
model's answers. Second, a session, such as a conversation, spans many steps, so \sysname must certify its state along
with its output. This allows any provider to take over the session and any third party to audit it. Third,
an LLM samples its output at random, and no party, the client included, may steer this randomness. Finally,
certification must not come at the price of responsiveness: a client should observe latency close to that of an
unreplicated inference engine.

To make providers with different GPUs agree, \sysname has them agree on a specification rather than on an
implementation. We call this principle \pitch, after the reference pitch to which the instruments of an orchestra
tune. Deterministic engines fix the order of their floating-point operations, an order that only one GPU type
reproduces. \sysname's \emph{canonical function} instead defines the result of inference itself, using exact
integer arithmetic that GPUs accelerate and whose result is the same in any order. Every correct provider
therefore computes the same bits, whatever its GPU and however its software schedules the computation.

Bitwise agreement turns verification into a comparison, on which \sysname builds a protocol that we call
\emph{verified generation}. The canonical function defines the state of a session as precisely as its output, so
providers sign a short commitment to the state together with the output. A client accepts a step once $f+1$
providers have signed the same output and state. A provider that takes over a session fetches the certified state
and checks it, or recomputes it. Sessions are independent of each other, so each client drives its own session and
asks further providers when one is slow or disagrees. To keep the sampling unbiased, the client first commits to
its input with a quorum of providers. Only then do the providers' signatures yield the randomness of the step, as
in a threshold coin~\cite{cachin2000random}. We mechanize the guarantees of verified generation in
Lean~4~\cite{moura2021lean4,artifact}.

Finally, \sysname keeps latency low by separating generation from verification. Generating an output takes one pass
through the model per token, whereas checking an output that already exists takes a single pass. One provider,
the \emph{executor}, therefore generates each step, and $f$ others verify it. Since the verifiers check only the
executor's output, the executor is free to generate with a stock engine and check its own drafts against the
canonical function on a second GPU before releasing them. This brings the client's latency close to the stock
engine's.

To evaluate \sysname, we implemented a prototype and ran its canonical function on eight models from 4B to 72B
parameters, across three NVIDIA GPU generations, two AMD generations, and an Apple M5 Max. Our experimental results show that the canonical function produces the same logits, the scores from which each
output token is chosen, on every GPU we ran. Compared to Hugging Face in 32-bit floating point (fp32) on MMLU,
GSM8K, and BFCL, it changes no answer on any dense model we evaluate. In contrast, stock vLLM in 16-bit floating point
(bf16) changes up to 8\%. When the executor drafts with a stock engine, each step after a session's first takes 1.11--1.24$\times$ stock vLLM's latency on
Llama-3.1-8B, from request to certificate. This holds from 8k to 128k tokens of context. The price of the canonical function is capacity: across eight offline
workloads on an H100, \sysname delivers 3.8--6.5$\times$ fewer tokens per GPU than stock vLLM. Finally, on pools of
5 to 15 servers that mix H100s and L4s, \sysname's throughput grows in proportion to the number of servers. A laptop's CPU suffices to convict a
faulty server.

\noindent In summary, this paper makes the following contributions:
\begin{itemize}[leftmargin=*]
      \item We introduce \pitch and a canonical inference function that GPUs of different generations and vendors
            compute bit for bit, while changing no fp32 answer on the dense models we evaluate
            (\cref{sec:function}).
      \item We show that bitwise agreement reduces BFT inference to consistent broadcast and $f+1$ matching
            statements. The resulting protocol, verified generation, certifies each step's output and state. It
            lets the executor compute the canonical function in any way, since the verifiers check only its output.
            We mechanize its four guarantees in Lean (\cref{sec:protocol}).
      \item We implement \sysname and evaluate it on GPUs of three vendors, showing that providers agree bit for
            bit, that drafting keeps a client's latency close to stock vLLM's, and that throughput grows with the
            number of servers (\cref{sec:evaluation}).
\end{itemize}

\section{System Overview}\label{sec:overview}

This section states our system model (\cref{sec:model}) and the goals of \sysname (\cref{sec:guarantees}), and shows
why replicating an existing inference engine does not meet them (\cref{sec:divergence}). It then gives a design
roadmap that starts from a strawman system (\cref{sec:design-overview}).

\subsection{System model}\label{sec:model}

\sysname serves an open-weight LLM on $n$ servers with heterogeneous GPUs, operated by independent providers. We
adopt the hybrid UpRight failure model~\cite{clement2009upright}, which separates safety faults from availability
faults. At most $f$ servers are \emph{Byzantine}: they may deviate arbitrarily from the protocol, sign forged
statements, \emph{equivocate} (tell different parties different things), or remain silent. At most $u$ servers are
\emph{faulty} in total, whether Byzantine or not. A faulty server that is not Byzantine suffers only omission
faults (crashing, stalling, or dropping messages) and keeps its stable storage intact. For example, a provider that
runs out of GPU capacity stalls and counts toward $u$. In contrast, a provider whose GPU or compiler bug silently
miscomputes counts toward $f$, because \sysname treats silent miscomputation as Byzantine behavior. An operator
who wants to tolerate a bug shared by all servers of one GPU architecture and toolchain counts all of these servers
within $f$, following Pirateship~\cite{mishra2026pirateship}. In summary, \sysname guarantees safety despite up to
$f$ Byzantine servers and liveness despite up to $u$ faulty servers, chosen independently. As in UpRight, this
requires $n \geq 2u+f+1$, which is the familiar $n \geq 3f+1$ when $u = f$.

We assume a standard public-key infrastructure (PKI) for digital signatures and a single threshold signature key pair generated once during setup via distributed key
generation (DKG)~\cite{gennaro2007secure}. \sysname makes no network synchrony assumptions for either safety or liveness: every step initiated by a correct client
completes asynchronously as soon as messages among correct parties are delivered. A client
is considered \emph{correct} if it follows the protocol, remains online for the duration of its step, and stores its session history. Safety holds even if the client is Byzantine,
and a client that crashes stalls only its own sessions. Finally, we assume that the request load admitted to each server is bounded, as enforced by standard fair-share admission control across clients.

Our correctness arguments rely on one assumption, which we call \emph{Exactness}. It bridges GPU arithmetic and BFT
replication. Every correct server computes \sysname's canonical function bit for bit on its GPU, however it generates
tokens. It also produces a well-formed \emph{key-value (KV) cache}, the state that a session carries from one step to
the next. We validate experimentally in \cref{sec:eval-exactness} that Exactness holds across every model and GPU we tested.

\subsection{System goals}\label{sec:guarantees}

A session is a chain of \emph{steps}. Each step takes a client-signed input, the \emph{sampling
      noise} (the randomness used to pick tokens), and the previous step's KV cache. It produces output tokens
and a new KV cache. A server vouches for a step by signing a \emph{statement} over its output. A
step's \emph{certificate} is the evidence the client keeps and hands to third parties, who check it locally
without contacting any server. The inputs, outputs, and certificates of a session's steps, in order, form its
\emph{chain}. \sysname provides three safety guarantees and one liveness guarantee:
\begin{description}[leftmargin=1.6em,labelindent=0pt,itemsep=0pt,topsep=4pt]
      \item[Integrity.] Every valid certificate for a step carries the exact output of the canonical function evaluated on the client's bound input, the step's sampling noise, and
            the certified KV cache of the preceding step.
      \item[Unbiasability.] Each step binds at most one input and derives a single sampling noise value. The bound input uniquely determines the noise. Neither the client nor
            any coalition of $f$ servers can predict the noise before the input is bound.
      \item[Accountability.] Any server that signs a statement that no correct server would sign, or that equivocates, can be
            convicted with a self-contained proof. Any third party can verify it given the step's starting KV cache. That
            cache can always be rebuilt by replaying the session's certified chain up to the first faulty step. Conversely,
            no correct server is ever convicted, regardless of the number of Byzantine servers.
      \item[Completion.] Every step initiated by a correct client is eventually certified.
\end{description}

\noindent In the common case, without faults, \sysname targets two performance goals. \emph{Low latency}: a client
can observe step latency close to a stock engine's. \emph{Scale-out}: the GPU work of a step does not grow with $n$,
so adding servers adds capacity.

\para{Byzantine clients} The three safety guarantees assume nothing about the client. They hold even when the
client is Byzantine and colludes with the Byzantine servers. Only Completion requires a correct client, and a
client that stops stalls only its own sessions. A Byzantine client that submits two inputs for a
single step, or that asks additional servers hoping for another output, gains nothing. Unbiasability ensures that
at most one input is bound and that this input fixes the sampling noise. Integrity ensures that every
certificate carries the canonical function's output.

\para{Sampling across sessions} Unbiasability applies to each step of a single session. At sampling
\emph{temperature} $T = 0$ the model picks the token with the largest logit, and at $T > 0$ it draws the token at
random. At $T > 0$ a client can open several sessions with the same input, obtain one certified output per session,
and show only the certificate it prefers. Each certified output is nonetheless a correct sample of the model on
that input, because Integrity holds in every session. The client thus chooses among samples just as any user of a
sampling model does by asking again. Selecting among sessions becomes an attack only when a third party treats one
certificate as \emph{the} answer of the model, as a prediction market does (\cref{sec:intro}). Such a relying party
defends itself by fixing the session identifier before the session starts, or by requiring $T = 0$. \sysname does not prevent this selection. %

We mechanize the threshold bound and all four guarantees in Lean~4, modeling the threshold signature as an ideal cryptographic primitive.
We wrote the theorem statements, and Claude Code~\cite{anthropic2025claudecode} generated the proofs, which Lean's kernel
checks against those statements (\Cref{app:proofs} explains why this is sound). Payment channels and weight or prompt confidentiality are out of scope.

\subsection{Why replicating an inference engine fails}\label{sec:divergence}\label{sec:motivation}

We now measure how far stock and
deterministic inference engines are from bitwise agreement, first on a single machine and then across GPU types.

\para{On one machine} The natural design layers BFT replication directly on top of a stock inference engine. Every provider runs stock vLLM~\cite{kwon2023vllm}, and the client accepts an
output once $f+1$ providers return the same tokens. This design fails even on a single machine.
In stock vLLM, routine serving optimizations such as continuous batching, prefix caching, and tensor parallelism change the order in which floating-point partial sums are accumulated. Floating-point addition is non-associative, so the same request on the same machine diverges after a median of only 46--169 generated tokens. This happens when requests are batched, prefixes are cached, or the model is split across GPUs. Under such a design, correct replicas disagree constantly. This makes it impossible to distinguish a Byzantine fault from benign floating-point drift.

The deterministic modes of vLLM and SGLang~\cite{vllm2026batchinvariance,sglang2025deterministic} make the
accumulation order independent of the batch, but only on some GPUs. vLLM, for instance, documents batch
invariance only for recent NVIDIA, AMD Instinct, and Intel GPUs.
Replication over them therefore requires every
provider to run the same supported GPU type with the same engine setup, the homogeneity that \cref{sec:intro}
argues against. %

\para{Across GPU types} Because dynamic batching and thread scheduling alter the order of floating-point additions, one might hope that
enforcing a fixed reduction order in software is enough to guarantee agreement. However, fixing the reduction order makes execution deterministic only within a single hardware and software configuration, not across different GPU architectures. Consider a single bf16 matrix
multiplication, the building block of every transformer linear layer, on a \emph{tensor core} (the GPU unit that executes matrix products, accumulating bf16 products in
fp32). When we compare an H100 and an L4, each GPU's fp32 tensor-core output
matches a bit-accurate model of its own tensor core on all 7,680 output elements we test. Yet only 48\% of those outputs are bitwise equal
between the H100 and the L4 (\cref{app:divergence}): the two GPU generations accumulate differently inside the hardware.
Rounding to bf16 then magnifies the difference. At layer 13, the divergence between the H100 and L4 hidden states is more than two orders of magnitude larger than
when intermediate bf16 rounding is omitted. Software kernel choices cause similar divergence even on the same GPU. On a single H100, switching LLM-42's~\cite{gond2026llm42} attention backend from
FlashAttention~3 to FlashInfer changes 63 of 64 generated sequences. In short, fixed-order floating-point arithmetic is tied to both a specific GPU architecture and a specific kernel implementation.

\para{Why not tolerate small differences}
Tolerance schemes such as TAO and TOPLOC~\cite{yao2025tao,ong2025toploc} keep stock engines and accept any token whose score lies within a threshold of the verifier's own.
This threshold must cover the largest difference between two correct runs. A Byzantine server can then pick any token within that threshold.
On one H100, two correct runs of stock bf16 Qwen2.5 at 32k context disagree on only 0.6–1.2\% of tokens. However, setting the threshold to
twice their worst difference admits a second token at 42\% of positions on the 0.5B model and over 99\% from 14B up  (\cref{app:tolerance}).
Covering rare disagreements thus opens a choice nearly everywhere.

In short, replicas must agree bit for bit. Fixing the order of floating-point sums does not carry across GPU types
or kernel implementations, and tolerating numerical differences hands the choice of token to the adversary. What
remains is to make the arithmetic result independent of the summation order.

\subsection{Design roadmap}\label{sec:design-overview}

We introduce \strawman, a strawman system, and refine it into \sysname one challenge at a time.

For each step in \strawman, the client signs its input and sends it, together with a random seed, to $f+1$ servers.
\strawman does not replicate a stock inference engine, which \cref{sec:divergence} rules out. Instead, it borrows
cross-GPU reproducibility from prior work such as Gensyn's Reproducible Execution
Environment (REE)~\cite{ortega2026ree}. Each server runs an engine that fixes the order of every
floating-point sum, giving up tensor cores to do so on every GPU. Each server generates the step's tokens from its own copy of the
session's KV cache (a server that holds none recomputes it from the session's first step) and signs the resulting
tokens. The client accepts the step once $f+1$ signed outputs match, and these signatures form the step's
certificate. Under this design, correct servers agree bit for bit on any GPU (REE returns the exact same output on
an H100 and an L4 for 20 of 20 sequences, \cref{sec:eval-exactness}). With at most $f$ Byzantine servers, at
least one of the $f+1$ signers is correct, so a certified output is the right one for that input and seed.

However, \strawman falls short on four counts.

\para{Challenge 1: Agreement without tensor cores is slow} Fixing the order of floating-point sums across every GPU
means leaving the tensor cores. On an H100 with an 8k prompt, REE takes 8.77$\times$ the time of stock vLLM per
decoded token and 27.6$\times$ the time to the first token with one request at a time (\cref{fig:cost}). With 16
requests, its throughput is 51.5$\times$ below stock vLLM, because stock engines gain from batching whereas REE
barely does. To address this challenge, \sysname does not fix the order of the sums, but makes the order
irrelevant. Its canonical function expresses every sum whose order may vary as an integer sum, computed on int8
tensor cores and exact in any order. Its precision changes no answer on the dense models we evaluate
(\cref{sec:arithmetic}).

\para{Challenge 2: The session's state is not certified} \strawman signs tokens only and places no signature over
the KV cache. As a result, a server that takes over a session, or a third party that audits a step, has nothing to
check a received KV cache against and must recompute it from the session's first step. Moreover, once state travels
between servers, a Byzantine server can hand over values on which the computation is undefined. To address this
challenge, \sysname fixes the representation of the KV cache and a short commitment to it. Servers sign this commitment
together with the tokens. \sysname also fixes a validity check over received state (\cref{sec:kv}). A joining server therefore fetches and
checks certified state instead of replaying (\cref{sec:amber}), and any third party can audit a single step
(\cref{sec:accountability}).

\para{Challenge 3: The client steers the sampling} At $T > 0$, a client that supplies the seed in \strawman can try
seeds until it likes the output. Letting the servers derive the seed from the input does not suffice. With quorums
of size $f+1$, a Byzantine client can send two different inputs to two disjoint groups of $f+1$ correct servers,
obtain a certificate for each, and publish the one it prefers. To address this challenge, the client first binds
its input with a quorum large enough that any two quorums share a correct server. A step thus has at most one
bound input. The servers' signature shares over that input combine into a unique threshold signature whose hash is the
sampling noise. The input fixes this noise, and no party knows it earlier
(\cref{sec:thresholds,sec:common-case}).

\para{Challenge 4: Every server generates} In \strawman, all $f+1$ servers produce the step's tokens one at a time,
the slowest way to compute them, and the client waits for exact generation. Even on tensor cores, generating
directly with the canonical function takes 1.52--1.93$\times$ the latency of stock vLLM
(\cref{sec:eval-owner}). An inference engine processes a
prompt in one pass (\emph{prefill}) and generates one token per pass (\emph{decode}). To address this challenge, one server, the \emph{executor}, generates the tokens, and the $f$ others, the
\emph{verifiers}, check them in a single prefill-shaped pass (\cref{sec:common-case}). The executor may also draft tokens with a stock engine and check them
against the canonical function on a second GPU before releasing them. This brings the latency that a client sees close to
stock (\cref{sec:owner-strategies}).

\Cref{sec:function} defines the canonical function (addressing Challenges~1 and~2) and \cref{sec:protocol} presents
the protocol, \emph{verified generation} (addressing Challenges~3 and~4). \Cref{fig:architecture} shows one step of
the resulting system.

\section{\sysname: The Canonical Function}\label{sec:function}

\strawman agrees across GPUs by fixing the order of every floating-point sum, which costs it the tensor cores
(Challenge~1), and it leaves the session's state uncertified (Challenge~2). \sysname takes another route, which we
call \pitch: servers agree on a specification, not on an implementation. Its \emph{canonical function} specifies inference down to the bit. Given a model's weights, a prior KV cache, an input, and sampling noise, it returns output tokens
and an updated KV cache.
\phantomsection\label{sec:portability}%
Servers agree on the function's result only. How kernels tile a matrix product, how requests are batched, and how a
model is split across GPUs, by tensor parallelism or by layer placement, is each server's choice. None of these
choices changes the result. We wrote two implementations that share no kernels (\cref{sec:evaluation}), and they agree bit
for bit on GPUs of three vendors (NVIDIA, AMD, and Apple). This includes the GPU of an Apple M5 Max laptop, which
lacks hardware 64-bit floating-point support (\cref{claim:bitwise}). We first describe the function's arithmetic
(\cref{sec:arithmetic}) and then how it represents the session's state (\cref{sec:kv}).

\subsection{Arithmetic}\label{sec:arithmetic}

The order of a sum matters only because floating-point addition rounds at every step. Instead of fixing that order,
as \strawman does, the canonical function removes the rounding. Every reduction whose accumulation order an
implementation may choose is an exact sum of integers. Integer addition without overflow is associative. It thus
yields the exact same result under any summation order, on any hardware architecture, and under any parallel
partitioning of the work. The Ozaki scheme~\cite{ozaki2012errorfree,ootomo2024dgemm} makes one matrix product exact, but inference also needs
exact attention, scalar operations between layers, sampling, and the KV cache. We fix every output bit across all of
these and multiply the released bf16 weights directly, without converting them to lower precision.

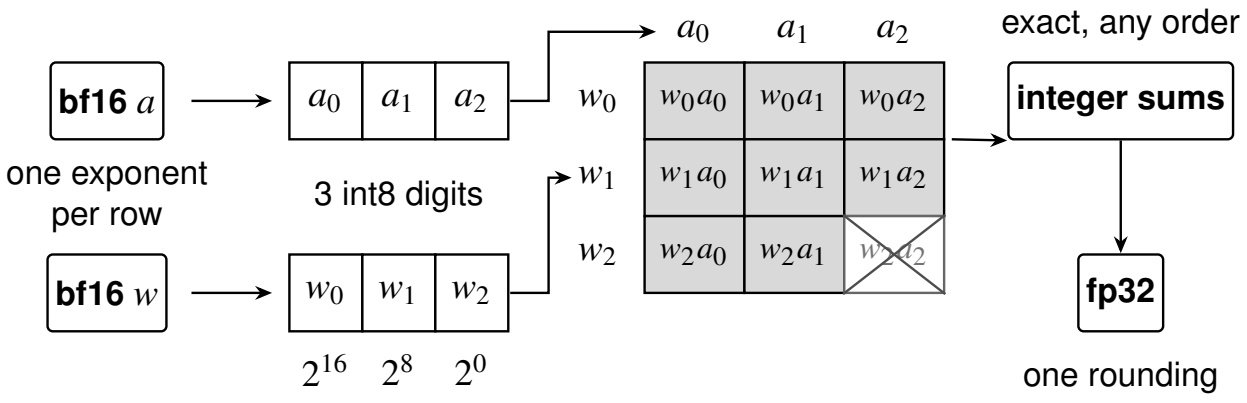
\begin{figure}[t]
  \centering
  \begingroup
\sffamily\fontsize{7}{7.8}\selectfont
\begin{tikzpicture}[x=1in,y=1in,line width=0.45pt,
  msg/.style={-{Stealth[length=3.2pt,width=2.6pt]}},
  bx/.style={draw,rounded corners=1pt,fill=white,inner sep=1.5pt,minimum height=0.2in,font=\sffamily\bfseries\fontsize{7}{7.5}\selectfont},
  dg/.style={draw,fill=white,minimum width=0.19in,minimum height=0.2in,inner sep=0pt,font=\sffamily\fontsize{7}{7.5}\selectfont},
  gc/.style={draw,fill=gray!30,minimum width=0.26in,minimum height=0.2in,inner sep=0pt,font=\sffamily\fontsize{6}{6.5}\selectfont},
  note/.style={inner sep=0.5pt,align=center,font=\sffamily\fontsize{7}{7.8}\selectfont}]
  \node[bx] (w) at (0.25,0.5) {bf16 $w$};
  \node[bx] (a) at (0.25,1.0) {bf16 $a$};
  \node[note] at (0.25,0.75) {one exponent\\per row};
  \foreach \y/\n in {1.0/a,0.5/w}{
    \foreach \i in {0,1,2}{
      \node[dg] at ({0.82+0.19*\i},\y) {$\n_\i$};
    }
    \draw[msg] (0.25+0.22,\y) -- (0.82-0.14,\y);
  }
  \foreach \i/\e in {0/16,1/8,2/0}{
    \node[note] at ({0.82+0.19*\i},0.3) {$2^{\e}$};
  }
  \node[note] at (1.01,0.75) {3 int8 digits};
  \foreach \i in {0,1,2}{
    \node[note] at (1.53,{1.0-0.2*\i}) {$w_\i$};
    \node[note] at ({1.78+0.26*\i},1.18) {$a_\i$};
    \foreach \j in {0,1,2}{
      \ifnum\numexpr\i+\j\relax<4
        \node[gc] at ({1.78+0.26*\j},{1.0-0.2*\i}) {$w_\i a_\j$};
      \fi
  }}
  \node[dg,minimum width=0.26in,draw=black!60,text=black!55,font=\sffamily\fontsize{6}{6.5}\selectfont] (g22) at (2.30,0.6) {$w_2a_2$};
  \draw[black!70] (g22.south west) -- (g22.north east) (g22.north west) -- (g22.south east);
  \draw[msg] (1.30,1.0) -- (1.40,1.0) -- (1.40,1.18) -- (1.68,1.18);
  \draw[msg] (1.30,0.5) -- (1.40,0.5) -- (1.40,0.8) -- (1.46,0.8);
  \node[bx] (s) at (2.89,1.0) {integer sums};
  \node[bx] (f) at (2.89,0.5) {fp32};
  \draw[msg] (2.45,0.9) -- (s.south west);
  \draw[msg] (s.south) -- (f.north);
  \node[note] at (2.89,1.2) {exact, any order};
  \node[note] at (2.89,0.28) {one rounding};
\end{tikzpicture}
\endgroup
  \caption{The exact linear layer.}
  \label{fig:digits}
\end{figure}

\para{Linear layers} A standard bf16 linear layer multiplies bf16 activation vectors by bf16 weight matrices on tensor cores and accumulates
the partial products in floating point. To make this reduction exact while still using hardware tensor cores, the canonical function decomposes floating-point rows into scaled integers, following the Ozaki scheme (\cref{fig:digits}). Specifically, for each row of weights and each row of activations, the function identifies the entry with the largest magnitude. It then rounds all entries in that row to a fixed grid, with an error of at most
$2^{-22}$ of that maximum. Each rounded value is then represented exactly in base $2^8$ as three signed int8 digits sharing a single
exponent for the entire row. Multiplying
a three-digit activation row by a three-digit weight row expands into nine pairwise int8 matrix multiplications. The canonical function executes the eight most significant digit products on int8 tensor cores
and accumulates their exact integer results in 32-bit integers. These cannot overflow for an inner dimension of up
to 43,690, and the largest in the models we evaluate is 29,568 (\cref{app:spec-bounds}). The function omits the ninth (least significant) digit product to save one ninth of
the compute. Because omitting the ninth product is part of the function's mathematical definition, every compliant implementation omits the exact same term and rounds the final integer sum
once to fp32. As we show in \cref{claim:accuracy}, a three-digit ($2^{-22}$) grid is fine enough to change zero benchmark answers across all dense models we evaluate. In contrast, a cheaper two-digit decomposition rounds away weights smaller than roughly $1/64$ of their row's maximum and measurably alters model outputs (\cref{app:precision}). Moreover, because the three int8
digits are computed deterministically on the fly from the bf16 weights, servers store only the standard
bf16 model checkpoint in memory. At peak hardware throughput, executing eight int8 matrix multiplications costs roughly 4$\times$ a single bf16 multiplication
(\cref{sec:eval-owner}).

\para{Attention} Self-attention contains two reductions over the context length: the dot product between query and key vectors, and the weighted sum of value vectors scaled by softmax probabilities. The canonical function makes both reductions exact in integers. First, it computes each query-key attention score as an exact integer from the three-digit representations
of the query and key rows, and rounds the score to fp32. After applying the scalar exponential, it quantizes the unnormalized attention weights onto a fixed 30-bit integer grid held as four int8 digits. As in reproducible
summation~\cite{demmel2013fast}, this fixed integer grid turns both the probability-value multiplication and the softmax normalization denominator into exact integer sums that execute on int8 tensor cores. Because integer addition is associative, attention outputs remain bitwise identical under any summation order or context chunking
for contexts up to $2^{18}$ keys (256k tokens). This allows a server with limited GPU memory to process long contexts in chunks without changing a single output bit
(\cref{claim:longcontext}).

\para{Everything else} Layer normalization accumulates its sum of squares as an exact integer before taking the
reciprocal square root. The remaining scalar and element-wise operations, such as activation functions and the
exponential of the softmax, are small expressions without reductions. For each of them, the specification fixes an
explicit sequence of basic IEEE~754 operations with round-to-nearest-even and no calls to platform math libraries.
Because the standard defines the bits of each basic operation, GPUs with compliant scalar units run these
expressions natively. A GPU that deviates from IEEE~754, such as the Apple M5's, instead computes them in integer
code. In mixture-of-experts layers, router logits use the exact linear layer so every server routes each token to
the same experts. Constants that platform math libraries round differently, such as rotary position embedding
(RoPE) tables, are fixed by the specification. Finally, sampling reads the temperature from the client's signed
input. At $T = 0$, it selects the argmax of the logits. At $T > 0$, it selects the argmax of the temperature-scaled
logits plus Gumbel noise derived from the step's sampling noise (\cref{sec:common-case}). The sampled token is thus
a deterministic function of the logits, the temperature, and the noise alone.

\subsection{KV representation}\label{sec:kv}

\strawman signs tokens only, so nothing lets a server check a KV cache that it receives (Challenge~2). For servers
to sign the session's state (\cref{sec:amber}), the canonical function fixes its representation, a commitment short
enough to sign, and a validity check. The KV cache has a single binary layout: keys and values are stored after
applying RoPE as three int8 digits with one shared exponent per row. These rows are partitioned into fixed-size
blocks of 512 token rows whose SHA-256 hashes form the leaves of a Merkle tree. The Merkle root serves as the compact cryptographic commitment to the KV cache that every server signs in its step statement (\cref{sec:protocol}).

A Merkle proof guarantees that a fetched KV block matches the root signed in a certificate. However, it does not by itself guarantee that the numbers inside a block produced by a Byzantine server are well-formed. A coalition of Byzantine servers could certify a malformed block containing extreme exponents or out-of-range digits. Subsequent integer sums over that block could then overflow, leaving the canonical function undefined. Every server therefore checks each KV block against a range validity
predicate, P\textsubscript{KV}, before computing over it. This predicate verifies that every row exponent lies in
$[-126, 60]$ and every reconstructed three-digit integer lies in $[-2^{22}, 2^{22}]$. These bounds guarantee that all attention scores over accepted blocks are finite and that no integer accumulator overflows.
Because every KV cache produced by the canonical function satisfies P\textsubscript{KV}, this check never rejects correct state. It takes only about one quarter of the time to
compute the block's SHA-256 hash.
The protocol relies on P\textsubscript{KV} in two places: when a server resumes a session from KV blocks fetched from a peer,
and when a third-party judge re-executes a disputed step during an audit (\cref{sec:protocol}).

\section{\sysname: Verified Generation}\label{sec:protocol}

With the canonical function, \strawman's servers agree bit for bit on any GPU, and the session's state has a
commitment they can sign. Two challenges remain: the client steers the sampling (Challenge~3), and every server
generates (Challenge~4). We solve both with a protocol called \emph{verified generation}.

Verified generation certifies a session step by step by combining three well-known distributed systems
primitives. First, consistent broadcast~\cite{reiter1994secure,cachin2011introduction} ensures that at most one
input is bound per step. Second, the threshold signature shares that bind the input also reconstruct a unique
threshold signature whose hash provides the step's sampling randomness, as in the threshold coin of Cachin et
al.~\cite{cachin2000random} and Ambulance's lane election~\cite{giridharan2026ambulance}. Finally, $f+1$ matching
signed statements certify the output, as in ZZ~\cite{wood2011zz}.

\begin{figure}[t]
  \centering
  \begingroup
\sffamily\fontsize{7}{8}\selectfont
\begin{tikzpicture}[x=0.975in,y=1in,line width=0.45pt,
  msg/.style={-{Stealth[length=3.2pt,width=2.6pt]}},
  late/.style={msg,densely dotted,black!50},
  bad/.style={msg,dashed},
  lbl/.style={draw,rounded corners=1pt,fill=white,inner xsep=1.4pt,inner ysep=1.3pt,
    font=\sffamily\bfseries\fontsize{7}{7.5}\selectfont},
  gpu/.style={lbl,fill=gray!30},
  who/.style={anchor=east,inner sep=1pt,font=\sffamily\bfseries\fontsize{7}{8}\selectfont},
  ph/.style={font=\sffamily\bfseries\fontsize{7}{7.5}\selectfont,text height=1.6ex,text depth=0.3ex},
  note/.style={inner sep=0.6pt,font=\sffamily\fontsize{6.5}{7}\selectfont},
  small/.style={font=\sffamily\fontsize{6.5}{7.2}\selectfont,align=left,inner sep=0.5pt}]
  \def\xl{0.36}\def\xr{3.34}

  \def\yc{0}\def\ya{-0.25}\def\yb{-0.44}\def\ys{-0.63}\def\yd{-0.82}
  \foreach \l/\r/\t in {0.36/1.10/1\,\,Bind,1.10/1.46/2\,\,Noise,1.46/1.98/3\,\,Execute,1.98/2.86/4\,\,Verify,
                        2.86/3.34/5\,\,Certify}{
    \fill[gray!8] (\l+0.008,0.12) rectangle (\r-0.008,-0.89);
    \node[ph] at ({(\l+\r)/2},0.2) {\t};
  }
  \foreach \y/\n in {\yc/Client,\ya/A,\yb/B,\ys/C,\yd/D}{
    \draw[gray!65] (\xl,\y) -- (\xr,\y);
    \node[who] at (\xl-0.02,\y) {\n};
  }
  \node[lbl] (in) at (0.50,\yc) {Input};
  \foreach \y/\x in {\ya/0.58,\yb/0.62,\ys/0.66,\yd/0.70}{\draw[msg] (in.south east) -- (\x,\y);}
  \foreach \y/\k in {\ya/1,\yb/2,\ys/3}{
    \node[lbl] (sh\k) at (0.86,\y) {Share};
    \draw[msg] (sh\k.north east) -- (1.21,\yc);
  }
  \node[lbl,draw=black!45,text=black!55] at (0.86,\yd) {Share};
  \node[lbl] (sg) at (1.26,\yc) {$\sigma$};
  \draw[msg] (sg.south east) -- (1.49,\ya);
  \draw[msg] (sg.south east) -- (1.52,\yb);
  \node[gpu,anchor=west] (gen) at (1.50,\ya) {Generate};
  \draw[msg] (gen.north east) -- (2.10,\yc);
  \node[gpu] (rep) at (2.42,\yb) {Verify};
  \draw[msg] (2.13,\yc) -- (rep.west);
  \draw[msg] (rep.north east) -- (2.86,\yc);
  \node[lbl,anchor=west] at (2.90,\yc) {Certificate};

\end{tikzpicture}
\endgroup
  \caption{One step in the common case (shaded: GPU work). $D$'s share arrives too late and is not needed ($t = 3$).}
  \label{fig:architecture}
\end{figure}
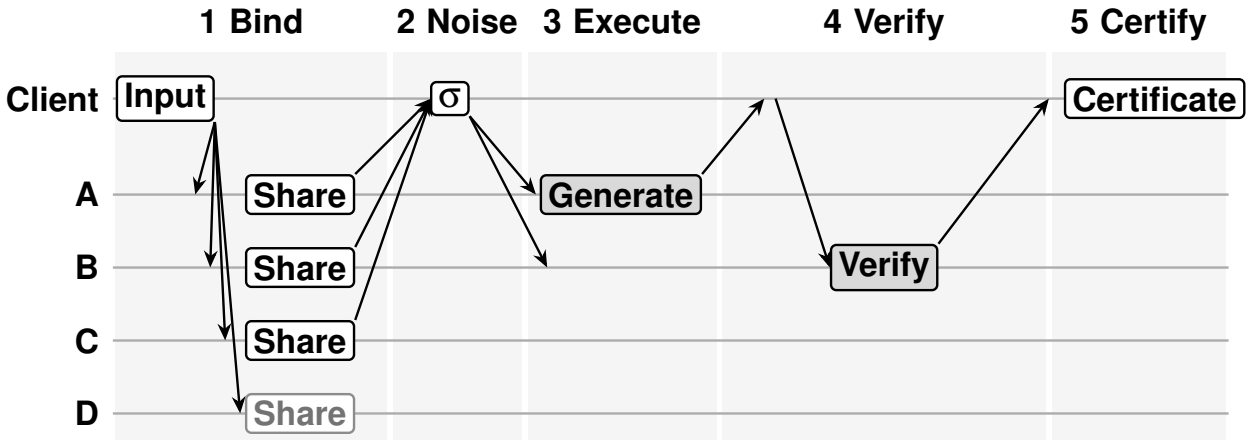

What \pitch adds to these primitives is that verifying a step is checking an equality (Exactness,
\cref{sec:model}). As a result, $f+1$ matching statements suffice whatever the number of servers. A differing
statement, which we call an \emph{\offkey}, thus proves a fault rather than numerical drift. Moreover, the same
statements certify the session's state (\cref{sec:amber}). \Cref{fig:architecture} shows one step, which we describe
with a running example of $n = 4$ servers ($A$ through $D$) and fault bounds $f = u = 1$.

\subsection{Sessions and thresholds}\label{sec:thresholds}

In \strawman the client steers the sampling (Challenge~3). A step therefore needs at most one input, and noise
that this input fixes and that nobody knows earlier. A unique threshold signature over the input
gives both, provided that any two groups of signers share a correct server.

Each server holds an individual key pair for signing statements and one share of a threshold signature key (\cref{sec:model}) with
reconstruction threshold $t = \lceil (n+f+1)/2 \rceil$. We choose this threshold to satisfy two requirements simultaneously. Unbiasability requires any two
quorums of $t$ servers to intersect in at least one correct server, which signs at most one input per step. Completion requires at least $t$ servers to remain responsive
when up to $u$ servers fail. This value of $t$ is the smallest threshold that satisfies both conditions, and such a threshold exists if and only if $n \geq 2u+f+1$
(\cref{app:proof-thresholds}). In our four-server example with $f = u = 1$, $t = 3$. The same $n$ servers can trade
$f$ against $u$: at $n = 10$, for example, \sysname runs $(f,u) = (1,4)$, $(2,3)$, or $(3,3)$
(\cref{sec:eval-committee}).

To start a session, a client chooses a unique session identifier that binds the client's public key, the model identifier, and the version of the canonical function.
Servers accept requests for that session only if signed by the client's key. Each step $k$ extends
the certified KV cache of step $k-1$ with a client-signed input prompt that also specifies the sampling
temperature and the maximum number of tokens to generate.

\subsection{The common case}\label{sec:common-case}

In \strawman every server generates the step's tokens (Challenge~4). Since checking tokens that already exist takes
a single prefill-shaped pass, \sysname lets one server, the \emph{executor}, generate, and
has the $f$ others, the \emph{verifiers}, replay its tokens. A step takes five actions (\cref{fig:architecture}). We
describe them when every server asked is correct and answers, and lift that assumption in \cref{sec:mismatch}.

\para{1: Bind} \emph{The client broadcasts its signed input for step $k$, together with the certificate of step $k-1$, to
  all $n$ servers.} Each correct server verifies the client's signature and the previous step's certificate. To prevent the client from binding multiple inputs for the same step, a correct server signs a threshold share for at most one
\emph{binding message} per step, namely the first valid one it receives. This message contains the session identifier, the step number $k$, the hash of the input, and the
Merkle root of step $(k-1)$'s KV cache. The server writes this binding message to stable storage before returning its threshold signature share.
If queried again for the exact same binding message, the server returns the same share. If queried for a different binding message at the same step,
it refuses.

Two different inputs therefore cannot both collect $t$ shares for one step, since any two sets of $t$ servers share a
correct server (\cref{sec:thresholds}), which signs only one. Writing the binding message to disk before returning
the share extends this guarantee to a server that crashes and restarts. Because the binding message includes the
previous root, the threshold signature also names the state that the step extends (\cref{sec:accountability}). In our running
example, the client collects $t = 3$ shares from $A$, $B$, and $C$ without waiting for the slow server $D$.

\para{2: Noise} \emph{The client combines the first $t$ valid shares into the unique threshold signature $\sigma$, whose hash $H(\sigma)$ serves as the step's sampling noise.}
Any $t$ valid shares give the same $\sigma$, so asking further servers cannot change the noise. Fewer than $t$ shares
reveal nothing about $\sigma$, and $t > f$, so neither the client nor any $f$ servers know the noise before the input
is bound. Binding the input and drawing the noise thus take one round of signatures and no GPU work.

\para{3: Execute} \emph{The client selects one server as the step's executor and $f$ other servers as verifiers, and sends them the input, $\sigma$, and the
  previous certificate.} The client is free to choose the executor and verifiers using any performance heuristic (such as network latency, current load, or GPU rental price) without affecting safety. Servers that
executed or verified step $k-1$ already hold its KV cache in memory, whereas a server newly assigned to the session first acquires that KV cache (\cref{sec:amber}).
The executor generates the step's output tokens under sampling noise $H(\sigma)$ using its chosen generation strategy
(\cref{sec:owner-strategies}) and streams the generated tokens through the client to the $f$ verifiers. It then signs a \emph{statement} committing to the session identifier, the
step number, $\sigma$, the generated tokens, and the Merkle root of the updated KV cache. To hide network round-trip latency, the executor can start prefilling the new input prompt while the client is still collecting threshold shares in Step~1. It keeps that prefilled state once $\sigma$ arrives and confirms that
the bound input and prior KV root match. In our running example, the client selects $A$ as executor and $B$ as
verifier.

\para{4: Verify} \emph{Each verifier replays the executor's generated tokens in a single forward pass and signs the same statement if every token
  and the final KV root match.} The replay is a single prefill-shaped pass over tokens that already exist, and it can be split into chunks and run on
any GPUs with spare capacity. The verifier's replay may
disagree with the executor at any token position or produce a different KV Merkle root. The executor may also fail to send tokens before the verifier's timeout. In either case, the verifier simply finishes generating
the remaining tokens of the step itself using the canonical function and signs the resulting statement. Every queried correct server is therefore guaranteed to return a
complete statement, and by Exactness all correct servers produce the exact same statement. In our example, $B$'s replay matches $A$'s statement.

\para{5: Certify} \emph{The binding message, its $t$ threshold shares, and $f+1$ matching signed statements form the step's certificate.} Because at most $f$
servers are Byzantine, at least one of the $f+1$ matching statements was signed by a correct server. That server verified that the output tokens and KV root equal the canonical function evaluated on
the bound input, sampling noise, and prior KV cache committed in $\sigma$. This establishes Integrity. The certificate is transferable: a third party that receives it with the signed input
checks the input hash, the $t$ shares, and the $f+1$ signatures without contacting any server.

In the common case, certifying a step requires one round of threshold signatures (overlapped with the executor's prompt prefill) and $f+1$ exact GPU
computations. These are one exact pass at the executor and $f$ single-pass replays at the verifiers. Crucially, the total GPU work per step depends only on $f$ and is independent of the committee size
$n$, because the remaining $n - (f+1)$ servers only sign a lightweight threshold share. Adding more servers to the committee therefore scales total token capacity linearly, while only the binding round's signature messages grow with $n$.

\subsection{Generating at stock latency}\label{sec:owner-strategies}

Only the executor generates now, but the client still waits for it to decode with the canonical function. The
verifiers, however, check the executor's tokens and never how it produced them: any way of generating works, as long
as the tokens that the executor releases are the canonical function's. We implement two executor strategies. Under
\emph{exact decode} (\sysexact), the executor computes the canonical function token by token on one GPU. Under
\emph{stock generation with self-verification} (\sysdraft), a stock engine (vLLM in bf16) drafts a few tokens at a
time on one GPU. A second GPU checks each draft against the canonical function in a single pass and corrects
it wherever it differs. Because the check of one draft runs while the stock engine drafts the next, after a
session's first step the client observes close to stock latency. This loop of drafting, verifying, and rolling back
builds on LLM-42~\cite{gond2026llm42}. \sysname\ changes the specification used to check the drafts.

The executor releases a token to the client and verifiers only after its
local exact check confirms it. The stock engine drafts only over the
session's certified history. Draft errors do not leave the executor, and a
correct executor does not sign over unchecked history. Disagreement
between two servers' statements therefore signals a fault. \sysdraft trades executor
GPU time for latency (\cref{sec:eval-owner}) without changing the protocol or its
$f+1$ exact computations per step.

\subsection{Mismatches and slow servers}\label{sec:mismatch}

So far every server the client asked was correct and answered. When one of them is Byzantine, crashed, or slow, the
client asks further servers.

Suppose verifier $B$ returns an \offkey, a signed statement that disagrees with executor $A$'s. The client does not
need to find out which of $A$ and $B$ is faulty. It asks a third server $C$ as an additional verifier, and
whichever statement $C$ matches reaches $f+1 = 2$ matching signatures and becomes the step's certificate. In
general, whenever the largest group of matching statements plus the answers still pending can no longer reach
$f+1$, the client asks as many further servers as are missing. Slow or crashed servers fall under the same rule. A
server that does not answer before the client's timeout is marked unresponsive and replaced. Its statement
still counts if it arrives later. Asking further servers never helps an attacker, because $\sigma$ already fixes
the input and the sampling noise, and $f$ Byzantine servers cannot produce $f+1$ matching statements on a wrong
result. In the common case, the client asks at most $u+f+1$ servers for a step (Completion,
\cref{app:completion}). A fault therefore adds work only to the step it affects: one exact computation per
replacement server. If that server was not serving the session, it first fetches or replays the previous KV cache (\cref{sec:amber}).

\subsection{Certified state}\label{sec:amber}

In \strawman a server that takes over a session replays it from its first step (Challenge~2). In \sysname, every
statement signs the Merkle root of the step's KV cache (\cref{sec:kv}). A certificate thus authenticates the session's
state as much as its tokens. A server that joins a session, as $C$ did above, needs the preceding step's KV cache. Any way of obtaining it is safe as long as every block matches the certified root and passes
P\textsubscript{KV}. \sysname supports two. First, the joining server can fetch the blocks from the servers that
signed the previous certificate. A Byzantine peer can refuse to serve a block, in which case the server pulls it
from another signer, but cannot forge or corrupt one.
Second, the joining server can obtain the session's chain of signed inputs and certificates from the client.
Starting from step~0, it reconstructs the KV cache locally by replaying them through the canonical function,
verifying each step's root against its certificate.
These two methods trade network bandwidth against local GPU compute, and a server can even combine them by fetching an earlier checkpoint and replaying only the most recent steps (\cref{claim:micro} evaluates this trade-off).
Importantly, history replay guarantees that liveness never depends on the availability of previous signers. In configurations where $u > f$, all $f+1$ servers that signed the previous certificate could crash simultaneously, and a newly queried server can still reconstruct the exact KV cache from the client's certified chain.
Authenticated KV fetching adapts PBFT's state transfer mechanism~\cite{castro2002practical} to LLM inference state.

\subsection{Accountability}\label{sec:accountability}

In \sysname, every threshold share and statement is signed, so a commission fault leaves
self-contained evidence that an external \emph{judge} can audit and punish the
server. A server that signs threshold shares for two different binding messages at the same step, or two different
statements under the same $\sigma$, is convicted by its two conflicting signatures. A server that signs a wrong
token sequence or a wrong KV root is convicted by re-executing that single step with the canonical function. A
server that signs a statement over a malformed KV cache is convicted by a KV block that has a valid Merkle proof
against the previous root and fails P\textsubscript{KV}. The client retains every signed statement it receives,
including those that did not enter the certificate. No correct server is ever convicted, regardless of the number of Byzantine servers.
 A correct server signs at most one binding message per step and one statement per $\sigma$, and
signs only outputs of the canonical function over KV blocks that pass P\textsubscript{KV}. This is why the binding
message carries the previous step's KV root. If $\sigma$ bound only the new input, $f+1$ Byzantine servers could
certify two different KV caches for step $k-1$. A correct server asked to extend both at step $k$ would then sign
two different statements under the same $\sigma$ and appear to equivocate. Beyond $f$ Byzantine servers, a wrong
output could be certified, but not covertly. Any two conflicting certificates for a step convict at least $f+1$
servers.
How to remove malicious servers is a reconfiguration outside the
common path and the scope of this paper.

\section{Evaluation}\label{sec:evaluation}

\para{Implementation} We implement \sysname~\cite{artifact} in about 15k lines of Python, Triton, and CUDA: a client
library, a server, and the canonical function's kernels for NVIDIA GPUs. The server uses stock vLLM as the drafter
(\cref{sec:owner-strategies}). It signs statements with Ed25519~\cite{bernstein2012ed25519} and binding
messages with BLS threshold signatures~\cite{boneh2004bls}. A second implementation, written from the specification
in 0.9k lines of PyTorch and sharing no kernels with the first, runs on CPUs, four AMD GPUs, and the GPU of an Apple M5 Max laptop. We wrote this code
with the assistance of Claude Code~\cite{anthropic2025claudecode}; the system architecture and protocol design are our own.

\para{Baselines} We evaluate both executor strategies of \cref{sec:owner-strategies}, \sysexact and \sysdraft,
against stock vLLM, which makes no promise of reproducibility. We also compare against four reproducible engines:
vLLM batch-invariant, SGLang deterministic, and LLM-42 (deterministic within one GPU type and configuration), and
Gensyn's REE in its fp32 mode (bitwise across GPU types; \cref{sec:related}). Committee experiments add
replicated-vLLM, which runs vLLM batch-invariant in place of \sysname's canonical function under verified
generation, on servers of one GPU type.

\para{Setup} We evaluate \sysname on NVIDIA L4, H100, and B200 GPUs, four AMD GPUs, and the GPU of an Apple M5 Max laptop, which
also runs the judge
(\cref{sec:eval-faults}).
Unless otherwise stated, we report Llama-3.1-8B. Throughput and latency use the eight workloads of LLM-42's
evaluation and multi-step conversations. Accuracy uses
MMLU~\cite{hendrycks2021mmlu}, GSM8K~\cite{cobbe2021gsm8k}, and BFCL~\cite{patil2025bfcl}. Every multi-server data point is the median of three runs.

\subsection{Exactness and accuracy}\label{sec:eval-exactness}

Every guarantee of \sysname rests on Exactness (\cref{sec:model}). Correct servers must return the exact same bits.
Even a single differing bit would make a correct server indistinguishable from a Byzantine one. Since an
exact function is useful only if it preserves the model's behavior, we also measure whether it changes the model's
answers.

\begin{table}[t]
  {\small
\begin{tabular*}{\columnwidth}{@{\extracolsep{\fill}}lcccc@{}}
\toprule
 & batching & chunk & tensor & H100 \\
 &  & budget & parallel & vs L4 \\
\midrule
vLLM batch-inv. & \yes & \no & \no & \no \\
SGLang det. & \yes & \yes & \no & \no \\
LLM-42 & \yes & ? & \no & \no$^\dagger$ \\
REE & n/a & n/a & n/a & \yes \\
\midrule
\sysname & \yes & \yes & \yes & \yes \\
\bottomrule
\end{tabular*}
\par}
  \caption{Bitwise reproducibility under common serving changes. Baselines run Qwen2.5-7B, and \sysname runs
    Llama-3.1-8B and Qwen models. ?: LLM-42 exposes only output tokens, which also matched for an engine without
    determinism. $^\dagger$Run with an L4 memory-fraction flag.}
  \label{tab:bitwise-systems}
\end{table}

\claimpara{claim:bitwise}{Across GPUs} The canonical function produces the same logits on every GPU we ran across eight models from 4B to 72B parameters of the
Llama, Qwen, and Gemma families, including the mixture-of-experts model Qwen3-30B-A3B. For every model and GPU, all 2,048 to 4,096 logit rows compared are bitwise equal to
the H100's (\cref{app:exactness}).
Its output also does not change with the batch, the
prefill chunk budget, the tensor-parallel degree (\cref{tab:bitwise-systems}), or across two compiler versions. In
contrast, vLLM batch-invariant, SGLang deterministic, and LLM-42 diverge as soon as the GPU changes from an H100 to
an L4 or the tensor-parallel degree changes. vLLM batch-invariant diverges even when its prefill chunk
budget changes on one GPU. Of the baselines run on two GPU types, REE is the only one that also agrees (20 of 20
sequences), at the cost that \cref{sec:eval-owner} measures. \phantomsection\label{claim:longcontext}At 64k to 128k
tokens, the canonical function stays bitwise identical across H100, B200, and L4 (7,583 of 7,583 logit rows) and
changes 0 of 440 answers against fp32, whereas REE runs out of memory beyond about 15k tokens on an H100
(Qwen2.5-7B).

\claimpara{claim:adversarial}{Adversarial inputs} A Byzantine client chooses its own inputs. We therefore fuzzed
both implementations with the inputs most likely to break an integer bound or flip a tie. These include the longest
accepted contexts, near-ties, and extreme temperatures. We found 0 mismatches, from over 50,000 logit rows per platform pair on three
models to 2 billion kernel outputs at the accumulator bounds (\cref{app:exactness}). Exactness remains an assumption of the model, and these tests are our evidence for it
on the inputs most likely to violate it.

\claimpara{claim:accuracy}{Accuracy} Compared to Hugging Face fp32 on MMLU, GSM8K, and BFCL, the canonical function
changes 0 answers on every dense model. In contrast, stock vLLM in bf16 changes up to 8\% of them. On the
mixture-of-experts model Qwen3-30B-A3B, the canonical function changes 0.2\% of MMLU answers, which is insignificant ($p = 0.5$).
\Cref{app:exactness} gives every model. On the dense models, the canonical function is therefore closer to the fp32
reference than the bf16 engine providers serve today.

\subsection{The cost of exactness}\label{sec:eval-owner}

\sysname's canonical function replaces each bf16 matrix product with eight int8 products (\cref{sec:arithmetic}).
We therefore expect it to add little cost when a layer processes one row, as in single-request decode, and to cost
the most when a layer processes thousands of rows, as in prompt prefill and large batches. We test this expectation
first on one GPU without replication, and then in the end-to-end latency a client sees on four servers, with and
without drafting.

\begin{figure}[t]
  \centering
  \includegraphics[width=\figw]{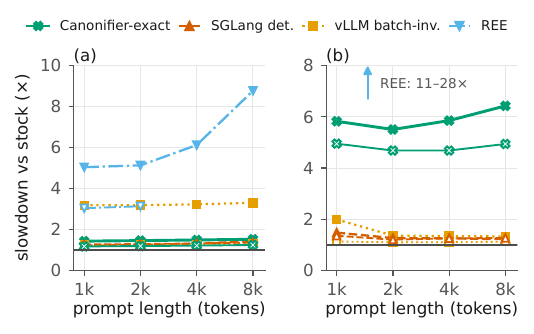}
  \caption{Overhead of exact execution with one request at a time, normalized to stock vLLM: (a) decode latency per token;
    (b) time to first token. Filled: H100; hollow: L4 (REE runs out of memory on the L4 at 4k and 8k).}
  \label{fig:cost}
\end{figure}

\claimpara{claim:batch1}{One request at a time} With one request at a time, \sysexact decodes about as fast as the
engines that are deterministic on one GPU type only (\cref{fig:cost}a). At 8k on an H100, it takes 1.53$\times$ the
time of stock vLLM per token, against 1.44$\times$ for SGLang deterministic and 8.77$\times$ for REE. \sysexact
keeps the tensor cores that REE gives up, and a decode step pushes a single row through each layer, so its eight
int8 products add little. The first token is where \sysexact pays (\cref{fig:cost}b): at 8k, it takes
6.42$\times$ stock on the H100 and 4.94$\times$ on the L4, against 27.6$\times$ for REE on the H100. Prefill pushes thousands of rows per layer, where an exact linear layer costs 5.1--6.1$\times$ its bf16
counterpart (\cref{app:cost}), whereas eight int8 products at twice the bf16 rate would cost 4$\times$.

\begin{table}[t]
  {\small
\setlength{\tabcolsep}{1.8pt}
\begin{tabular*}{\columnwidth}{@{\extracolsep{\fill}}lcccc@{}}
\toprule
 & \multicolumn{2}{c}{Llama-3.1-8B} & \multicolumn{2}{c}{Qwen3-8B} \\
\cmidrule(lr){2-3}\cmidrule(l){4-5}
Context, sessions & \colexact & \coldraft & \colexact & \coldraft \\
\midrule
8k, 1 & 1.52 & 1.16 & 1.57 & 1.17 \\
32k, 1 & 1.59 & 1.14 & 1.63 & 1.12 \\
64k, 1 & 1.64 & 1.11 & n/a & n/a \\
128k, 1 & 1.78 & 1.20 & n/a & n/a \\
8k, 8 & 1.84 & 1.24 & 1.89 & 1.30 \\
32k, 8 & 1.90 & 1.11 & 1.93 & 1.13 \\
\bottomrule
\end{tabular*}
\par}
  \caption{Median latency of 200-token steps after each session's first, reported as a ratio to stock vLLM. \sysname
    is measured from client request to certificate on four H100 servers in three areas at $(f,u) = (1,1)$, and stock
    vLLM runs on one unreplicated H100. Rows give context length and concurrent sessions; n/a marks lengths beyond
    Qwen3-8B's native 32k context.}
  \label{tab:owner-latency}
\end{table}

\claimpara{claim:owner}{Drafting at the executor} Because a client acts on the certificate rather than on unchecked
tokens, the latency that matters is the time from request to certificate. \sysdraft completes each
step after a session's first in 1.11--1.30$\times$ stock vLLM's time. This holds on four H100 servers in three areas,
across Llama-3.1-8B and Qwen3-8B from 8k to 128k tokens of context (32k for Qwen3-8B; one or eight sessions). In the same setting,
\sysexact takes 1.52--1.93$\times$ (\cref{tab:owner-latency}). Drafting does not accelerate a session's first step,
which prefills the whole context exactly and therefore takes 2.3--11$\times$ stock from 8k to 128k, drafted or not
(\cref{app:cost}). Fixing each step's input and noise adds about 2\% to step latency.
Drafting reduces later-step latency because the exact check reads tokens that already exist and runs alongside
generation. The price is a second GPU: at the executor, \sysdraft uses 1.24--1.51$\times$ as much GPU time per token
as \sysexact (\cref{app:cost}). Drafting therefore shifts the cost of exactness from client latency to provider GPUs.
With a window of $w = 8$ tokens, drafting leaves the certified output unchanged (0 mismatches in 5,551 steps, 1k to
32k).

\begin{figure}[t]
  \centering
  \includegraphics[width=\figw]{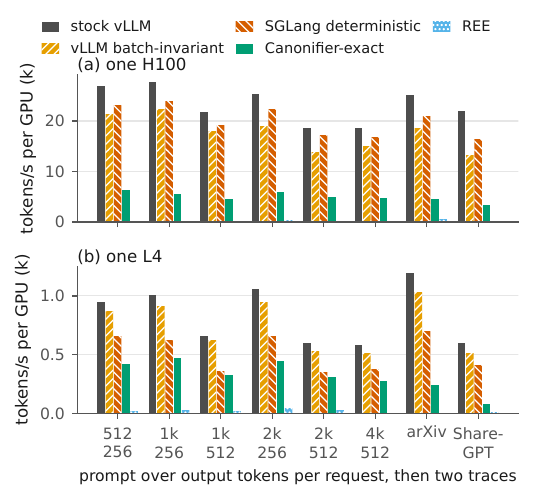}
  \caption{Offline batch throughput per workload, measured in prompt and generated tokens per second on one GPU.}
  \label{fig:offline}
\end{figure}

\claimpara{claim:offline}{Offline throughput} Throughput is the highest price of exactness. With every request submitted at
once (offline, as in LLM-42's evaluation), \sysexact delivers 3.8--6.5$\times$ fewer tokens per GPU than stock vLLM
on an H100 across the eight workloads. SGLang deterministic loses about 1.1--1.3$\times$ and REE, which serves
one request at a time, 55--290$\times$ (\cref{fig:offline}). The cause is the same as for the first token: a batch fills the rows of every linear layer.
\sysdraft does not escape it: it delivers 0.095--0.18$\times$ stock per GPU, less than \sysexact
(\cref{app:pool}).

\begin{figure}[t]
  \centering
  \includegraphics[width=\figw]{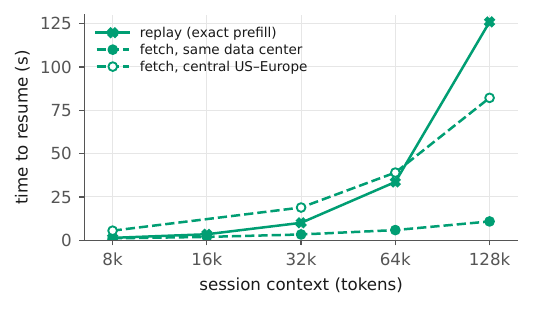}
  \caption{Time to resume a session on an H100: local history replay versus fetching and verifying the certified KV
    cache from an idle peer.}
  \label{fig:amber}
\end{figure}

\claimpara{claim:micro}{Resuming a session} A server asked to execute or verify a step of a session it has not served
must first obtain its KV cache. Replaying history spends GPU time, whereas fetching certified KV from a peer spends
bandwidth and, over long distances, latency. Because the KV cache is certified (\cref{sec:amber}), the server
verifies every fetched block without trusting the peer. \Cref{fig:amber} compares both options. Within one data
center, fetching is faster at every length (10.8\,s against 126\,s at 128k), so a server should fetch. Between the
central US and Europe (109\,ms round trip), it should replay up to 64k and fetch at 128k (82.2\,s against 126\,s).

\subsection{The cost of a verified step}\label{sec:eval-committee}

In the common case, verified generation requires $f+1$ exact computations per step whatever the committee size $n$
(\cref{sec:common-case}). We test this end to end in three ways: against stock vLLM and replicated-vLLM under load,
as $n$ and $f$ grow, and across pools that mix GPU types. Unless stated otherwise, executors run \sysexact and sessions open with a 1k- or 8k-token prompt. By default, each step returns at most 32 tokens, and every later step adds about 56 input tokens over the
certified KV cache. Throughput is
verified tokens per second, and latency is the time from a step's request to its certificate.

\begin{figure}[t]
  \centering
  \includegraphics[width=\figw]{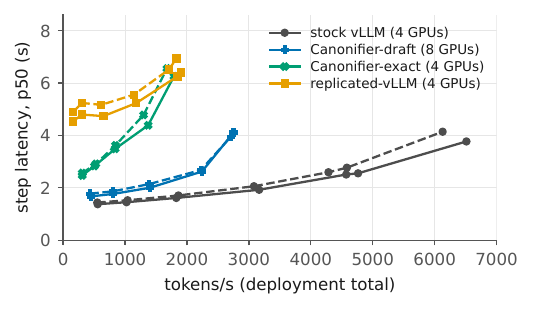}
  \caption{Step latency against throughput: four servers with two H100s each in two US regions at $(f,u) = (1,1)$ (the legend gives each system's GPUs);
    200-token steps after each session's first. Solid: Llama-3.1-8B; dashed: Qwen3-8B.}
  \label{fig:latency-throughput}
\end{figure}

\claimpara{claim:deployment}{Latency and throughput} On Llama-3.1-8B with 8k-token prompts and 200-token steps
(\cref{fig:latency-throughput}), stock vLLM has the lowest latency at every load, followed by \sysdraft and
\sysexact. \sysexact stays lower in latency than replicated-vLLM, which requires servers of one GPU type, until the
two meet at 15 sessions per client, where it certifies about as many tokens (1,790 against 1,845 tokens/s). \sysdraft
peaks at 2,752 tokens/s on eight GPUs (the drafter uses a second GPU, \cref{sec:owner-strategies}), and stock vLLM
peaks at 6,512 tokens/s. Stock vLLM runs unreplicated and verifies nothing, whereas each \sysname or replicated-vLLM
server executes its own client's steps and verifies those of the other server in its region. Each replicated-vLLM
verifier regenerates the step in parallel with the executor, whereas each \sysname verifier replays the executor's
tokens in a single pass (\cref{sec:common-case}). \Cref{app:verified} repeats the comparison on agent steps that
append 2,048 tokens and generate at most 32. There, prefill dominates. At its capacity of 11 sessions per
client, \sysexact certifies 2.5$\times$ fewer steps than replicated-vLLM and 10$\times$ fewer than stock.

\begin{figure}[t]
  \centering
  \includegraphics[width=\figw]{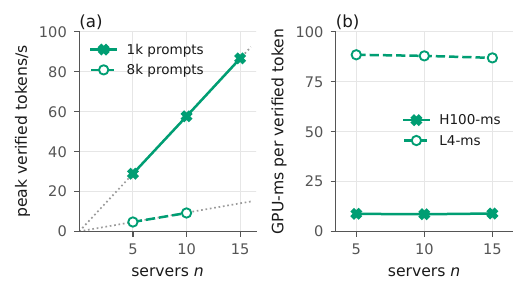}
  \caption{Scaling committee size across pools of 5, 10, and 15 servers in London and Belgium (two H100s per three L4s, Llama-3.1-8B,
    \sysexact executors, $f = 1$): (a) peak throughput; (b) GPU time per verified token at low load, with 1k-token prompts.}
  \label{fig:scaling-n}
\end{figure}

\claimpara{claim:committee}{Scaling} A step costs $f+1$ exact computations whatever the number of servers
(\cref{sec:common-case}), so adding servers adds capacity, and raising $f$ adds one replay per step. We test pools of 5, 10, and 15 servers (two H100s per three L4s) at $f = 1$, rotating every role across all servers. With 1k-token prompts, peak
throughput grows proportionally to $n$ (\cref{fig:scaling-n}): 28.9, 57.6, and 86.7 verified tokens/s, or 5.8 per server at every $n$. Exactly $f+1$ servers computed each of the 107,498 steps certified without a re-ask.
\phantomsection\label{claim:scalingf}On 10 of these servers, each increment of $f$ up to 3 adds one replay, 2.0\,ms of
H100 time and 22.7\,ms of L4 time per verified token, within 2.0\% of that prediction (\cref{app:verified}). Adding
servers therefore buys proportional capacity, while $f$ sets the GPU cost of a step.

\claimpara{claim:gpumix}{Mixing GPU types} With an H100 executor at $f = 1$, a pool of two H100s and two L4s
certifies the same exact tokens as four H100s at more than half their throughput on 1k-token prompts (39.6 against
65.8 verified tokens/s; \cref{app:pool}). A cheaper GPU thus pays off as a verifier on short prompts. On 8k-token
prompts, the L4 verifiers become the bottleneck (7.43 against 15.8), and an L4 executor sets the whole pool's pace
(18.2 against 18.0 for four L4s at 1k).

\subsection{Behavior under faults}\label{sec:eval-faults}

\begin{figure}[t]
  \centering
  \includegraphics[width=\figw]{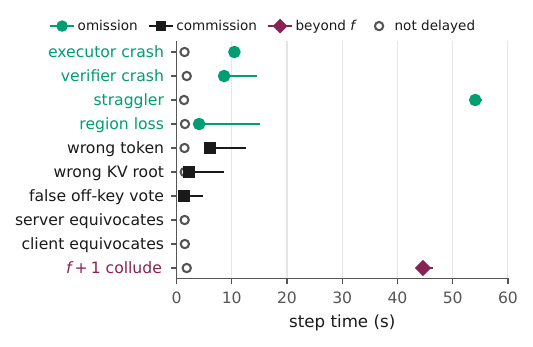}
  \caption{Step latency per fault kind: ten servers (4 H100 and 6 L4) in three regions at $(f,u) = (1,4)$,
    1k-token prompts. Filled: median delayed step, line to the slowest.}
  \label{fig:faults}
\end{figure}

Completion guarantees that every step of a correct client is certified, and Accountability guarantees that any
server signing what no correct server would is convicted (\cref{sec:guarantees}). We test both by injecting faults
into ten servers (4 H100 and 6 L4) in three regions at $(f,u) = (1,4)$. Following
UpRight~\cite{clement2009upright}, we divide server faults into \emph{omission} faults, where a server stops answering, and
\emph{commission} faults, where a server signs something that a correct server would not. We also let the client
equivocate. \Cref{fig:faults} gives, for each fault kind, how long the affected steps took.

\claimpara{claim:faults}{Faults} Under each of the nine fault kinds, at 1k, every session of a correct client is
certified to its last step. After an omission, the client asks further servers, at once when a crash closes the
connection and at its deadline when a server straggles. A commission fault needs no deadline, since the \offkey that
exposes it counts toward the certificate. A straggler therefore costs the most. The client waits about three times
as long as the slowest correct reply, and an affected step takes 54.1\,s at the median. With the other kinds, an
affected step takes 1.3\,s (a false \offkey) to 10.5\,s (an executor crash) at the median, and an equivocation
delays no step. A faulty server therefore delays a client the most by answering slowly, not by lying. A straggler
makes the client wait out its deadline, whereas an \offkey lets it ask another server at once.

Accountability holds in these runs. The judge convicts the server behind each of the four commission faults, and no
correct server. With
$f+1$ colluding servers, which exceeds what \sysname tolerates, wrong steps are certified, 13--19 per run
(\cref{sec:guarantees}). Even then, in every run the judge convicts both colluders and no correct server. These verdicts
need none of the servers' hardware: on the laptop's CPU, the judge convicts exactly the same servers on one step
from each commission fault and from a collusion run.

\section{Related Work}\label{sec:related}

\sysname applies consistent broadcast, a threshold coin, and $f+1$ matching statements (\cref{sec:protocol}) to
trusted inference. They could not be used there while correct replicas disagreed. Since the canonical function makes
verification an equality check, those statements suffice at any committee size and certify session state, while a
differing statement proves a fault.

\para{Deterministic inference} Thinking Machines~\cite{he2025defeating} introduced batch-invariant kernels, which
vLLM~\cite{vllm2026batchinvariance} and SGLang~\cite{sglang2025deterministic} integrated as deterministic modes.
LLM-42~\cite{gond2026llm42} lowers their cost by verifying fast drafts against a deterministic path, and
Vosti~\cite{qin2026vosti} formally verifies a deterministic engine. However, all of these engines, and recent
extensions~\cite{chu2026margingate,qi2026blocklock,zhang2026tbik}, reproduce an output only within one GPU
architecture and configuration (\cref{sec:divergence}), as Yuan et
al.~\cite{yuan2025nondeterminism} also document across architectures. Software
simulators~\cite{xie2026mmasim,badash2026hawkeye,cankaya2026bitexact} instead model or replay one GPU's arithmetic
in software. Directly on GPUs, Cooper et al.~\cite{cooper2026accelerating} achieve bitwise agreement for linear
layers across three NVIDIA GPU generations with fixed-configuration kernels that upcast to fp32.
DetLLM~\cite{barry2026detllm} runs a quantized 0.6B model entirely in integers across NVIDIA GPUs and CPUs. However,
none agrees bit for bit across GPU vendors on tensor cores without quantization. \sysname's canonical function does
so for the complete model, including attention and sampling.

\para{Verified inference} The closest works to ours are Verde~\cite{arun2025verde} and Gensyn's
REE~\cite{ortega2026ree}. Verde combines reproducible operators (RepOps; also RepDL~\cite{xie2025repdl}), which fix
floating-point reduction order across GPUs, with refereed delegation under a trusted referee. REE applies RepOps to
inference.
However, REE gives up tensor cores (\cref{sec:design-overview}). Its int8 mode recovers them for linear layers by
quantizing the model, which changes 8.4\% of 285 MMLU answers against fp32 and still takes 5--22$\times$ stock's
time to the first token (\cref{app:more}). Other schemes give up exact output integrity. They accept outputs
within a numerical tolerance (\cref{sec:divergence})~\cite{yao2025tao,ong2025toploc} or check against a trusted
verifier, as SVIP~\cite{sun2024svip} and DiFR~\cite{karvonen2025difr} do. Optimistic systems such as
EigenAI~\cite{alves2026eigenai} and opML~\cite{conway2024opml} instead run deterministic kernels on a single
declared hardware architecture and resolve challenges by re-execution in trusted execution environments (TEEs),
whereas \sysname certifies each step before the client acts on it.

\para{Byzantine fault tolerance} FastPay~\cite{baudet2020fastpay}, Pesto~\cite{surip2025pesto}, and
Picsou~\cite{frank2025picsou} avoid full state-machine replication when the workload needs no global total order.
\sysname does the same across independent sessions. Sintr~\cite{li2026sintr} verifies outputs by
redundant execution~\cite{kapritsos2012eve} on clients rather than servers, assuming deterministic replicas that
\sysname's canonical function provides for LLM inference across heterogeneous GPUs. Separating an abstract
specification from replica implementations goes back to BASE~\cite{rodrigues2001base}, whose wrappers translate
state across distinct implementations. Because floating-point logits cannot be reconciled after the fact, \sysname
defines the arithmetic itself down to the bit. For accountability, \sysname convicts Byzantine servers with
transferable evidence, as PeerReview~\cite{haeberlen2007peerreview} does.

\para{Trusted hardware and proofs} Instead of replicating inference, TEEs attest that an enclave ran a binary, but
concentrate trust in one silicon vendor and remain vulnerable to physical and side-channel attacks such as
TEE.fail~\cite{chuang2026teefail}. Zero-knowledge proofs remove hardware trust at the prover's
expense~\cite{sun2024zkllm}. Concurrently with our work, FlashProve~\cite{anthropic2026flashprove} uses an exact
integer formulation like \sysname to prove a 400B mixture-of-experts model at 66--94$\times$ the GPU compute of
vLLM. Its proofs are publicly verifiable and keep weights private, though they cover only greedy decoding and
contexts up to 1,024 tokens.

\section{Conclusion}\label{sec:conclusion}

We presented \sysname, a BFT inference system where independent providers with heterogeneous GPUs
serve LLM sessions and certify every step with $f+1$ matching statements. By requiring providers to agree on an exact integer canonical function, \sysname enables BFT replication across diverse GPU architectures. It preserves model accuracy and, with drafting, achieves near-stock client latency.

\ifpublish
    \section*{Acknowledgments}
    This work is partially supported by Mysten Labs.
\fi

\bibliographystyle{plain}
\bibliography{references}

\begin{thebibliography}{10}

\bibitem{alves2026eigenai}
David~Ribeiro Alves, Vishnu Patankar, Matheus Pereira, Jamie Stephens, Nima
  Vaziri, and Sreeram Kannan.
\newblock {EigenAI}: Deterministic inference, verifiable results.
\newblock arXiv:2602.00182, 2026.

\bibitem{anthropic2025claudecode}
{Anthropic}.
\newblock Claude code.
\newblock \url{https://claude.com/claude-code}, 2025.

\bibitem{artifact}
{\sysname}: prototype, {Lean} proofs and experiment data.
\newblock \artifacturl, 2026.

\bibitem{arun2025verde}
Arasu Arun, Adam~St. Arnaud, Alexey Titov, Brian Wilcox, Viktor Kolobari{\'c},
  Marc Brinkmann, Oguzhan Ersoy, Ben Fielding, and Joseph Bonneau.
\newblock Verde: Verification via refereed delegation for machine learning
  programs.
\newblock arXiv:2502.19405, 2025.

\bibitem{babel2025mysticeti}
Kushal Babel, Andrey Chursin, George Danezis, Anastasios Kichidis, Lefteris
  Kokoris-Kogias, Arun Koshy, Alberto Sonnino, and Mingwei Tian.
\newblock Mysticeti: Reaching the latency limits with uncertified {DAGs}.
\newblock In {\em Network and Distributed System Security Symposium (NDSS)},
  2025.

\bibitem{badash2026hawkeye}
Erez Badash, Dan Boneh, Ilan Komargodski, and Megha Srivastava.
\newblock Hawkeye: Reproducing {GPU}-level non-determinism.
\newblock In {\em Conference on Machine Learning and Systems (MLSys)},
  volume~8, pages 1830--1842, 2026.

\bibitem{barry2026detllm}
Nathan Barry.
\newblock Eliminating nondeterminism in {LLM} inference via integer-only
  arithmetic.
\newblock In {\em 10th Machine Learning for Systems Workshop at NeurIPS}, 2026.

\bibitem{baudet2020fastpay}
Mathieu Baudet, George Danezis, and Alberto Sonnino.
\newblock {FastPay}: High-performance {Byzantine} fault tolerant settlement.
\newblock In {\em 2nd ACM Conference on Advances in Financial Technologies
  (AFT)}, pages 163--177, 2020.

\bibitem{bernstein2012ed25519}
Daniel~J. Bernstein, Niels Duif, Tanja Lange, Peter Schwabe, and Bo-Yin Yang.
\newblock High-speed high-security signatures.
\newblock {\em Journal of Cryptographic Engineering}, 2(2):77--89, 2012.

\bibitem{boneh2004bls}
Dan Boneh, Ben Lynn, and Hovav Shacham.
\newblock Short signatures from the {Weil} pairing.
\newblock {\em Journal of Cryptology}, 17(4):297--319, 2004.

\bibitem{cachin2011introduction}
Christian Cachin, Rachid Guerraoui, and Lu{\'\i}s Rodrigues.
\newblock {\em Introduction to Reliable and Secure Distributed Programming}.
\newblock Springer, second edition, 2011.

\bibitem{cachin2000random}
Christian Cachin, Klaus Kursawe, and Victor Shoup.
\newblock Random oracles in {Constantinople}: Practical asynchronous
  {Byzantine} agreement using cryptography (extended abstract).
\newblock In {\em Proceedings of the Nineteenth Annual ACM Symposium on
  Principles of Distributed Computing (PODC)}, pages 123--132, 2000.

\bibitem{cankaya2026bitexact}
Naci Cankaya.
\newblock Bit-exact {AI} inference verification without performance tradeoffs.
\newblock arXiv:2606.00279, 2026.

\bibitem{castro2002practical}
Miguel Castro and Barbara Liskov.
\newblock Practical {Byzantine} fault tolerance and proactive recovery.
\newblock {\em ACM Transactions on Computer Systems}, 20(4):398--461, November
  2002.

\bibitem{christopher2026missing}
David Christopher.
\newblock The missing layer in {AI}-resolved prediction markets.
\newblock Bankless,
  \url{https://www.bankless.com/read/missing-layer-ai-prediction-markets},
  January 2026.
\newblock 30 January 2026; accessed 26 November 2026.

\bibitem{chu2026margingate}
Kexin Chu, Yang Zhou, and Wei Zhang.
\newblock {MarginGate}: Sparse margin-triggered verification for
  batch-invariant {LLM} inference.
\newblock arXiv:2605.30218, May 2026.

\bibitem{chuang2026teefail}
Jalen Chuang, Alex Seto, Nicolas Berrios, Stephan van Schaik, Christina Garman,
  and Daniel Genkin.
\newblock {TEE.fail}: Breaking trusted execution environments via {DDR5} memory
  bus interposition.
\newblock In {\em 47th IEEE Symposium on Security and Privacy (S\&P)}, pages
  4408--4426, San Francisco, CA, USA, May 2026. IEEE.

\bibitem{clement2009upright}
Allen Clement, Manos Kapritsos, Sangmin Lee, Yang Wang, Lorenzo Alvisi, Mike
  Dahlin, and Taylor Rich{\'e}.
\newblock {UpRight} cluster services.
\newblock In {\em Proceedings of the ACM SIGOPS 22nd Symposium on Operating
  Systems Principles (SOSP)}, pages 277--290, 2009.

\bibitem{cobbe2021gsm8k}
Karl Cobbe, Vineet Kosaraju, Mohammad Bavarian, Mark Chen, Heewoo Jun, Lukasz
  Kaiser, Matthias Plappert, Jerry Tworek, Jacob Hilton, Reiichiro Nakano,
  Christopher Hesse, and John Schulman.
\newblock Training verifiers to solve math word problems.
\newblock arXiv:2110.14168, 2021.

\bibitem{cohan2018arxiv}
Arman Cohan, Franck Dernoncourt, Doo~Soon Kim, Trung Bui, Seokhwan Kim, Walter
  Chang, and Nazli Goharian.
\newblock A discourse-aware attention model for abstractive summarization of
  long documents.
\newblock In {\em Proceedings of the 2018 Conference of the North American
  Chapter of the Association for Computational Linguistics (NAACL-HLT), Volume
  2 (Short Papers)}, pages 615--621, 2018.

\bibitem{conway2024opml}
KD~Conway, Cathie So, Xiaohang Yu, and Kartin Wong.
\newblock {opML}: Optimistic machine learning on blockchain.
\newblock arXiv:2401.17555, 2024.

\bibitem{cooper2026accelerating}
Liam Cooper, Shinnung Jeong, Hyeran Jeon, Jeffrey Young, and Hyesoon Kim.
\newblock Accelerating the mitigation of {LLM} inference nondeterminism across
  {GPU} architectures.
\newblock arXiv:2609.25624, 2026.

\bibitem{moura2021lean4}
Leonardo de~Moura and Sebastian Ullrich.
\newblock The {Lean} 4 theorem prover and programming language.
\newblock In {\em Proceedings of the 28th International Conference on Automated
  Deduction (CADE-28)}, volume 12699 of {\em Lecture Notes in Computer
  Science}, pages 625--635. Springer, 2021.

\bibitem{demmel2013fast}
James Demmel and Hong~Diep Nguyen.
\newblock Fast reproducible floating-point summation.
\newblock In {\em 21st IEEE Symposium on Computer Arithmetic (ARITH)}, pages
  163--172, 2013.

\bibitem{eu2024aiact}
{European Parliament and Council of the European Union}.
\newblock Regulation ({EU}) 2024/1689 of the {European Parliament} and of the
  {Council} of 13 {June} 2024 laying down harmonised rules on artificial
  intelligence ({Artificial Intelligence Act}).
\newblock Official Journal of the European Union, OJ L, 2024/1689, 12.7.2024,
  \url{http://data.europa.eu/eli/reg/2024/1689/oj}, July 2024.

\bibitem{forrest1997diverse}
Stephanie Forrest, Anil Somayaji, and David~H. Ackley.
\newblock Building diverse computer systems.
\newblock In {\em Proceedings of the Sixth Workshop on Hot Topics in Operating
  Systems (HotOS-VI)}, pages 67--72, 1997.

\bibitem{frank2025picsou}
Reginald Frank, Micah Murray, Chawinphat Tankuranand, Junseo Yoo, Ethan Xu,
  Natacha Crooks, Suyash Gupta, and Manos Kapritsos.
\newblock Picsou: Enabling replicated state machines to communicate
  efficiently.
\newblock In {\em 19th USENIX Symposium on Operating Systems Design and
  Implementation (OSDI 25)}, pages 39--56, Boston, MA, 2025. USENIX
  Association.

\bibitem{gennaro2007secure}
Rosario Gennaro, Stanis{\l}aw Jarecki, Hugo Krawczyk, and Tal Rabin.
\newblock Secure distributed key generation for discrete-log based
  cryptosystems.
\newblock {\em Journal of Cryptology}, 20(1):51--83, 2007.

\bibitem{giridharan2026ambulance}
Neil Giridharan, Shubham Mishra, Lorenzo Alvisi, Natacha Crooks, Benjamin
  Marsh, Hein Meling, Kartik Nayak, and Grzegorz Prusak.
\newblock Ambulance: Saving {BFT} through racing.
\newblock In {\em 20th USENIX Symposium on Operating Systems Design and
  Implementation (OSDI 26)}, pages 1325--1347, Seattle, WA, 2026. USENIX
  Association.

\bibitem{gond2026llm42}
Raja Gond, Aditya~K. Kamath, Ramachandran Ramjee, and Ashish Panwar.
\newblock {LLM-42}: Enabling determinism in {LLM} inference with verified
  speculation.
\newblock In {\em Proceedings of the ACM SIGOPS 32nd Symposium on Operating
  Systems Principles (SOSP)}, pages 916--931, Prague, Czech Republic, 2026.

\bibitem{gcp_gpu_availability}
{Google Cloud}.
\newblock Troubleshoot resource availability errors.
\newblock Compute Engine documentation,
  \url{https://docs.cloud.google.com/compute/docs/troubleshooting/troubleshooting-resource-availability},
  2026.
\newblock Accessed November 2026.

\bibitem{gumbel1954statistical}
Emil~Julius Gumbel.
\newblock {\em Statistical Theory of Extreme Values and Some Practical
  Applications}, volume~33 of {\em National Bureau of Standards Applied
  Mathematics Series}.
\newblock U.S. Government Printing Office, 1954.

\bibitem{haeberlen2007peerreview}
Andreas Haeberlen, Petr Kouznetsov, and Peter Druschel.
\newblock {PeerReview}: Practical accountability for distributed systems.
\newblock In {\em Proceedings of the ACM SIGOPS 21st Symposium on Operating
  Systems Principles (SOSP)}, pages 175--188, 2007.

\bibitem{he2025defeating}
Horace He and {Thinking Machines Lab}.
\newblock Defeating nondeterminism in {LLM} inference.
\newblock Thinking Machines Lab: Connectionism,
  \url{https://thinkingmachines.ai/blog/defeating-nondeterminism-in-llm-inference/},
  September 2025.
\newblock Accessed 2026-11-12.

\bibitem{hendrycks2021mmlu}
Dan Hendrycks, Collin Burns, Steven Basart, Andy Zou, Mantas Mazeika, Dawn
  Song, and Jacob Steinhardt.
\newblock Measuring massive multitask language understanding.
\newblock In {\em International Conference on Learning Representations (ICLR)},
  2021.

\bibitem{tor2018diversity}
irl.
\newblock Strength in numbers: Measuring diversity in the {Tor} network.
\newblock Tor Project blog,
  \url{https://blog.torproject.org/strength-numbers-measuring-diversity-tor-network},
  December 2018.
\newblock Accessed November 2026.

\bibitem{kapritsos2012eve}
Manos Kapritsos, Yang Wang, Vivien Quema, Allen Clement, Lorenzo Alvisi, and
  Mike Dahlin.
\newblock All about {Eve}: Execute-verify replication for multi-core servers.
\newblock In {\em 10th USENIX Symposium on Operating Systems Design and
  Implementation (OSDI 12)}, pages 237--250, Hollywood, CA, 2012. USENIX
  Association.

\bibitem{karvonen2025difr}
Adam Karvonen, Daniel Reuter, Roy Rinberg, Luke Marks, Adri{\`a}
  Garriga-Alonso, and Keri Warr.
\newblock {DiFR}: Inference verification despite nondeterminism.
\newblock arXiv:2511.20621, 2025.

\bibitem{kwon2023vllm}
Woosuk Kwon, Zhuohan Li, Siyuan Zhuang, Ying Sheng, Lianmin Zheng, Cody~Hao Yu,
  Joseph~E. Gonzalez, Hao Zhang, and Ion Stoica.
\newblock Efficient memory management for large language model serving with
  {PagedAttention}.
\newblock In {\em Proceedings of the 29th Symposium on Operating Systems
  Principles (SOSP)}, pages 611--626, Koblenz, Germany, 2023.

\bibitem{li2026sintr}
Austin~T. Li, Daniel~H. Lee, Lorenzo Alvisi, Natacha Crooks, and Florian
  Suri-Payer.
\newblock Sintr: Safe interactive transactions in the presence of {Byzantine}
  clients.
\newblock In {\em Proceedings of the ACM SIGOPS 32nd Symposium on Operating
  Systems Principles (SOSP)}, pages 768--783, Prague, Czech Republic, 2026.

\bibitem{maddison2014astar}
Chris~J. Maddison, Daniel Tarlow, and Tom Minka.
\newblock {A*} sampling.
\newblock In {\em Advances in Neural Information Processing Systems 27 (NIPS)},
  pages 3086--3094, 2014.

\bibitem{mao2025skyserve}
Ziming Mao, Tian Xia, Zhanghao Wu, Wei-Lin Chiang, Tyler Griggs, Romil
  Bhardwaj, Zongheng Yang, Scott Shenker, and Ion Stoica.
\newblock {SkyServe}: Serving {AI} models across regions and clouds with spot
  instances.
\newblock In {\em Proceedings of the Twentieth European Conference on Computer
  Systems (EuroSys)}, pages 159--175, Rotterdam, Netherlands, 2025.

\bibitem{mei2025helix}
Yixuan Mei, Yonghao Zhuang, Xupeng Miao, Juncheng Yang, Zhihao Jia, and Rashmi
  Vinayak.
\newblock Helix: Serving large language models over heterogeneous {GPUs} and
  network via max-flow.
\newblock In {\em Proceedings of the 30th ACM International Conference on
  Architectural Support for Programming Languages and Operating Systems
  (ASPLOS), Volume 1}, pages 586--602, Rotterdam, Netherlands, 2025.

\bibitem{miao2024spotserve}
Xupeng Miao, Chunan Shi, Jiangfei Duan, Xiaoli Xi, Dahua Lin, Bin Cui, and
  Zhihao Jia.
\newblock {SpotServe}: Serving generative large language models on preemptible
  instances.
\newblock In {\em Proceedings of the 29th ACM International Conference on
  Architectural Support for Programming Languages and Operating Systems
  (ASPLOS), Volume 2}, pages 1112--1127, La Jolla, CA, USA, 2024.

\bibitem{mishra2026pirateship}
Shubham Mishra, Jo{\~a}o Gon{\c{c}}alves, Chawinphat Tankuranand, Neil
  Giridharan, Natacha Crooks, Heidi Howard, and Chris Jensen.
\newblock Pirateship: Append-only ledgers for (mostly) trusted execution
  environments.
\newblock In {\em Proceedings of the ACM SIGOPS 32nd Symposium on Operating
  Systems Principles (SOSP)}, pages 730--745, Prague, Czech Republic, 2026.

\bibitem{ong2025toploc}
Jack~Min Ong, Matthew~Di Ferrante, Aaron Pazdera, Ryan Garner, Sami Jaghouar,
  Manveer Basra, Max Ryabinin, and Johannes Hagemann.
\newblock {TOPLOC}: A locality sensitive hashing scheme for trustless
  verifiable inference.
\newblock In {\em Proceedings of the 42nd International Conference on Machine
  Learning (ICML)}, volume 267 of {\em Proceedings of Machine Learning
  Research}, pages 47196--47211, 2025.

\bibitem{ootomo2024dgemm}
Hiroyuki Ootomo, Katsuhisa Ozaki, and Rio Yokota.
\newblock {DGEMM} on integer matrix multiplication unit.
\newblock {\em The International Journal of High Performance Computing
  Applications}, 38(4):297--313, 2024.

\bibitem{ortega2026ree}
Dio Ortega, James Decker, and Judson Boneville.
\newblock Introducing {REE}: Reproducible execution environment.
\newblock Gensyn blog, \url{https://www.gensyn.ai/news/ree}, March 2026.
\newblock Accessed 2026-11-12.

\bibitem{ozaki2012errorfree}
Katsuhisa Ozaki, Takeshi Ogita, Shin'ichi Oishi, and Siegfried~M. Rump.
\newblock Error-free transformations of matrix multiplication by using fast
  routines of matrix multiplication and its applications.
\newblock {\em Numerical Algorithms}, 59(1):95--118, 2012.

\bibitem{google2025ap2}
Stavan Parikh and Rao Surapaneni.
\newblock Powering {AI} commerce with the new {Agent Payments Protocol}
  ({AP2}).
\newblock Google Cloud Blog,
  \url{https://cloud.google.com/blog/products/ai-machine-learning/announcing-agents-to-payments-ap2-protocol},
  September 2025.
\newblock Accessed 2026-11-23.

\bibitem{patil2025bfcl}
Shishir~G. Patil, Huanzhi Mao, Fanjia Yan, Charlie Cheng-Jie Ji, Vishnu Suresh,
  Ion Stoica, and Joseph~E. Gonzalez.
\newblock The {Berkeley} function calling leaderboard ({BFCL}): From tool use
  to agentic evaluation of large language models.
\newblock In {\em Proceedings of the 42nd International Conference on Machine
  Learning (ICML)}, volume 267 of {\em Proceedings of Machine Learning
  Research}, pages 48371--48392. PMLR, 2025.

\bibitem{qi2026blocklock}
Xiuyuan Qi, Pedro Reviriego, Javier Conde, and Shanshan Liu.
\newblock {BlockLock}: Reproducible {LLM} inference with fixed batch geometry.
\newblock arXiv:2611.06977, November 2026.

\bibitem{qin2026vosti}
Jianxing Qin, Alexander Du, Danfeng Zhang, Matthew Lentz, and Danyang Zhuo.
\newblock Vosti: Specifying, implementing, and verifying deterministic {LLM}
  inference.
\newblock arXiv:2609.38981, 2026.

\bibitem{redman2026delphi}
Jamie Redman.
\newblock {Gensyn} network debuts {Delphi}, a permissionless {AI} prediction
  market platform, on mainnet.
\newblock Bitcoin.com News,
  \url{https://news.bitcoin.com/gensyn-network-debuts-delphi-a-permissionless-ai-prediction-market-platform-on-mainnet/},
  April 2026.
\newblock 22 April 2026; accessed 26 November 2026.

\bibitem{reiter1994secure}
Michael~K. Reiter.
\newblock Secure agreement protocols: Reliable and atomic group multicast in
  {Rampart}.
\newblock In {\em Proceedings of the 2nd ACM Conference on Computer and
  Communications Security (CCS)}, pages 68--80, 1994.

\bibitem{anthropic2026flashprove}
Roy Rinberg, Alex Allain, Alessandro Chiesa, Miranda Christ, Rahul Dalal,
  Giacomo Fenzi, Ben Mayer, and Guy Weissenberg.
\newblock Progress on provable inference for large language models.
\newblock Anthropic research post,
  \url{https://www.anthropic.com/research/provable-inference}, November 2026.
\newblock Accessed 2026-11-26.

\bibitem{rodrigues2001base}
Rodrigo Rodrigues, Miguel Castro, and Barbara Liskov.
\newblock {BASE}: Using abstraction to improve fault tolerance.
\newblock In {\em Proceedings of the 18th ACM Symposium on Operating Systems
  Principles (SOSP)}, pages 15--28, Banff, Alberta, Canada, 2001.

\bibitem{sharegpt}
{ShareGPT\_Vicuna\_unfiltered}.
\newblock Hugging Face dataset,
  \url{https://huggingface.co/datasets/anon8231489123/ShareGPT_Vicuna_unfiltered}.
\newblock Accessed 2026-11-26.

\bibitem{sun2024zkllm}
Haochen Sun, Jason Li, and Hongyang Zhang.
\newblock {zkLLM}: Zero knowledge proofs for large language models.
\newblock In {\em Proceedings of the 2024 ACM SIGSAC Conference on Computer and
  Communications Security (CCS)}, pages 4405--4419, Salt Lake City, UT, USA,
  October 2024.

\bibitem{sun2024svip}
Yifan Sun, Yuhang Li, Yue Zhang, Yuchen Jin, and Huan Zhang.
\newblock {SVIP}: Towards verifiable inference of open-source large language
  models.
\newblock arXiv:2410.22307, 2024.

\bibitem{surip2025pesto}
Florian Suri-Payer, Neil Giridharan, Liam Arzola, Shir Cohen, Lorenzo Alvisi,
  and Natacha Crooks.
\newblock Pesto: Cooking up high performance {BFT} queries.
\newblock In {\em Proceedings of the ACM SIGOPS 31st Symposium on Operating
  Systems Principles (SOSP)}, pages 529--554, Seoul, Republic of Korea, 2025.

\bibitem{sglang2025deterministic}
{The SGLang Team}.
\newblock Towards deterministic inference in {SGLang} and reproducible {RL}
  training.
\newblock LMSYS Org blog,
  \url{https://lmsys.org/blog/2025-09-22-sglang-deterministic/}, September
  2025.
\newblock Accessed 2026-11-12.

\bibitem{vllm2026batchinvariance}
{vLLM Project}.
\newblock Batch invariance.
\newblock vLLM documentation,
  \url{https://docs.vllm.ai/en/v0.26.0/features/batch_invariance/}, 2026.
\newblock Accessed 2026-11-12.

\bibitem{weng2022mlaas}
Qizhen Weng, Wencong Xiao, Yinghao Yu, Wei Wang, Cheng Wang, Jian He, Yong Li,
  Liping Zhang, Wei Lin, and Yu~Ding.
\newblock {MLaaS} in the wild: Workload analysis and scheduling in large-scale
  heterogeneous {GPU} clusters.
\newblock In {\em 19th USENIX Symposium on Networked Systems Design and
  Implementation (NSDI)}, pages 945--960, 2022.

\bibitem{wood2011zz}
Timothy Wood, Rahul Singh, Arun Venkataramani, Prashant Shenoy, and Emmanuel
  Cecchet.
\newblock {ZZ} and the art of practical {BFT} execution.
\newblock In {\em Proceedings of the Sixth Conference on Computer Systems
  (EuroSys)}, pages 123--138, 2011.

\bibitem{xie2026mmasim}
Peichen Xie, Shuotao Xu, Yang Wang, Fan Yang, and Mao Yang.
\newblock Bit-accurate modeling of {GPU} matrix multiply-accumulate units:
  Demystifying numerical discrepancy and accuracy.
\newblock In {\em 59th IEEE/ACM International Symposium on Microarchitecture
  (MICRO)}, 2026.
\newblock arXiv:2511.10909.

\bibitem{xie2025repdl}
Peichen Xie, Xian Zhang, and Shuo Chen.
\newblock {RepDL}: Bit-level reproducible deep learning training and inference.
\newblock arXiv:2510.09180, 2025.

\bibitem{yao2025tao}
Jianzhu Yao, Hongxu Su, Taobo Liao, Zerui Cheng, Huan Zhang, Xuechao Wang, and
  Pramod Viswanath.
\newblock {TAO}: Tolerance-aware optimistic verification for floating-point
  neural networks.
\newblock In {\em Proceedings of the 21st European Conference on Computer
  Systems (EuroSys)}, pages 1515--1532, Edinburgh, Scotland, UK, 2026.

\bibitem{yuan2025nondeterminism}
Jiayi Yuan, Hao Li, Xinheng Ding, Wenya Xie, Yu-Jhe Li, Wentian Zhao, Kun Wan,
  Jing Shi, Xia Hu, and Zirui Liu.
\newblock Understanding and mitigating numerical sources of nondeterminism in
  {LLM} inference.
\newblock In {\em Advances in Neural Information Processing Systems 38
  (NeurIPS)}, pages 169819--169851. Curran Associates, Inc., 2025.

\bibitem{zhang2026tbik}
Ziyang Zhang, Xinheng Ding, Jiayi Yuan, Rixin Liu, Huizi Mao, Jiarong Xing, and
  Zirui Liu.
\newblock Deterministic inference across tensor parallel sizes that eliminates
  training-inference mismatch.
\newblock In {\em Proceedings of the 43rd International Conference on Machine
  Learning (ICML)}, volume 306 of {\em Proceedings of Machine Learning
  Research}, pages 155026--155042. PMLR, 2026.

\end{thebibliography}

\clearpage
\appendix
\crefalias{section}{appendix}\crefalias{subsection}{subappendix}\crefalias{subsubsection}{subsubappendix}
\label{app:start}%
\ifpublish\else
    \noindent{\large\bfseries Supplementary material for ``\papertitle''}\par\medskip
\fi
\section{The Canonical Function in Detail}\label{app:spec}

This section states the rules that fix the canonical function's bits. The artifact holds the full
specification~\cite{artifact} and a reference implementation of it. In our deployments, every certified step was
regenerated alone, without batching, in a fresh process, and matched (0 mismatches in 74,381 steps over 306 runs). \Cref{app:spec-rows,app:spec-sums,app:spec-scalar} define what the function
computes. \Cref{app:spec-bounds} shows that no accumulator of our implementations overflows, and
\cref{app:spec-scope} gives the inputs the function covers. Throughout, RN rounds to the nearest integer, ties to
even, and $\mathrm{RN}_{32}$ rounds to binary32 the same way.

\subsection{Rows as Integers}\label{app:spec-rows}

Every reduction in the function is an exact integer sum. One representation makes this possible. It applies to every
weight, activation, key, value, and query row.

The function rounds each row to a grid set by its largest magnitude $m$. Let $e$ be the integer with
$2^{e-1} \le m < 2^{e}$. It is at least $-126$. A zero row has $e = 0$. Each entry $x$ becomes the integer
$q = \mathrm{RN}(x \cdot 2^{22-e})$. So $|q| \le 2^{22}$. Three int8 digits hold it:
$q = 2^{16} d_0 + 2^{8} d_1 + d_2$. The top digit $d_0$ lies in $[-64, 64]$. The others lie in $[-128, 127]$.
Powers of two are built from their bits, never by a math library.

A weight's digits depend only on the bf16 weight and its row's $e$. A server therefore stores the bf16 checkpoint and
expands the digits as it computes. The KV cache keeps key and value rows in this form, with one exponent per head and
row. On Llama-3.1-8B, it takes 198,656 bytes per token, 1.5$\times$ bf16's.

\subsection{Exact Reductions}\label{app:spec-sums}

Each reduction multiplies digits on int8 tensor cores, sums the products exactly, and rounds the result once.

In a linear layer, each output combines four level sums, $A_\ell = \sum_{i+j=\ell} d^{W}_i d^{X}_j$ for
$\ell = 0, \dots, 3$, over the inner dimension $K$. The fifth level, $d^{W}_2 d^{X}_2$, is not part of the function.
The four levels combine exactly. The result is rounded once to binary32. It is then scaled by $2^{e^W + e^X - 36}$. A
subnormal result is rounded once more, the same way on every GPU. Under tensor parallelism, each rank holds part of
the inner dimension. The row's $e$ is the maximum over ranks. The ranks' integers add.

Attention uses the same construction twice. A score applies it to a query row and a key row, over the head dimension
$D$, and the integer is rounded to binary32. To compute the softmax's exponential identically on every GPU, without a
math library, the function works in base 2. A power of two with an integer exponent is exact, so only the
fractional part needs a polynomial, and the specification fixes that polynomial. The function therefore writes
$\exp(x/\sqrt{D})$, for an unscaled score $x$, as $2^{x \cdot c_D}$, with the constant
$c_D = \mathrm{RN}_{32}(\log_2 e/\sqrt{D})$. The score $s_j$ is $x_j \cdot c_D$ rounded to binary32, its second rounding.
Each probability is $p_j = 2^{s_j - \max_i s_i}$, and it is 0 when the exponent rounds below $-125$. So $p_j \in [0,1]$, and the largest is exactly~1. The normalizer is $Z = \sum_j \mathrm{RN}(p_j \cdot 2^{30})$.

The value products reuse these probabilities. Each probability is also rounded for its value row: $\mathrm{RN}(p_j \cdot 2^{g_j})$, with
$g_j = \max(30 + e^{V}_j - e^{V}_{\max}, -126)$. Here $e^{V}_j$ is the exponent of key $j$'s value row.
$e^{V}_{\max}$ is the largest over the keys the query attends to. Four int8 digits hold the rounded probability. It
multiplies the value digits as level sums. The least significant level is not part of the function. With $T$ the
total, the output is
$\mathrm{RN}_{32}(\mathrm{RN}_{32}(T) \cdot 2^{e^{V}_{\max} - 44}) / \mathrm{RN}_{32}(\mathrm{RN}_{32}(Z) \cdot 2^{-30})$.

Normalization reduces exactly too. RMSNorm and QK-norm round each entry to an integer below $2^{40}$, or below $2^{39}$ above a
hidden size of 4,096. They sum the squares exactly. The sum is converted once to binary64. It is divided by the
hidden size, giving the mean square. The model's constant $\epsilon$, which keeps the square root away from zero, is
added to it in binary64. A correctly rounded reciprocal square root follows.

Every sum above is an exact integer. Any order and any split of a sum therefore gives the same bits, provided no
accumulator overflows (\cref{app:spec-bounds}).

\subsection{Operations That Are Not Sums}\label{app:spec-scalar}

The remaining operations act on one element at a time. For each, the specification fixes a sequence of basic
IEEE~754 operations. The standard defines the bits of each basic operation, so any compliant scalar unit computes the
same result.

Every operation is an explicit round-to-nearest binary32 or binary64 operation. There is no
flush-to-zero and no approximate instruction. A multiply and an add are never contracted unless the specification
writes a fused operation. SiLU is $x / (1 + E(-x))$, with $E$ a fixed binary32 exponential. Gemma-3's GELU-tanh is
correctly rounded to binary32. RoPE tables are correctly rounded and shipped as data, identified by their SHA-256
hash.

Routing follows the same rules. A mixture-of-experts layer picks its top experts by the exact router logits. On equal logits, the
lower expert index wins. The router weights each chosen expert by its exponential, divided by their sum. That
exponential is correctly rounded to binary32. Experts combine in a fixed order.

Sampling does too. At temperature $T > 0$, the token is the argmax of
$\mathrm{RN}_{32}(\mathrm{RN}_{32}(l_j / T) + g_j)$, where $g_j$ is Gumbel noise. By the Gumbel-max
trick~\cite{gumbel1954statistical,maddison2014astar}, this samples exactly from the softmax at temperature $T$. It
needs no cumulative sum over the vocabulary. The noise is a fixed function of $H(\sigma_k)$, the hash of the step's
threshold signature, the position, and $j$. A 32-bit hash $h$ gives $u = (h + \tfrac{1}{2}) \cdot 2^{-32}$, exact in
binary64. Then $g_j = \mathrm{RN}_{32}(-\log(-\log u))$. The logarithm is a fixed sequence of binary64 operations. So
$g_j \in [-3.13, 22.88]$. At $T = 0$, the function uses the logits alone. The token is the smallest index that
attains the maximum, with $-0 = +0$. $T$ is a binary32 bit pattern. A negative, $-0$, infinite, or NaN $T$ is invalid.

\subsection{Why No Sum Overflows}\label{app:spec-bounds}

The function is defined by exact integers, not by accumulator widths. Any width that holds a sum gives the same bits.
Int8 tensor cores accumulate in int32, so our implementations use int32 wherever the bounds allow, and int64
elsewhere. \Cref{tab:accumulators} lists every sum. The bounds follow from the digit ranges of
\cref{app:spec-rows}.

Attention needs the most care, because its sums grow with the context, up to $2^{18}$ keys. No int32 accumulator
sums over the whole context. For the value products, keys are processed in splits of at most $2^{15}$. Within a
split, each level sum is at most $3 \cdot 2^{14} \cdot 2^{15} < 2^{31}$. Across splits, the sums are int64, and the
total stays below $2^{63}$. Each term of the normalizer is at most $2^{30}$. It splits into a high part, at most
$2^{22}$, and a low byte. An int32 accumulator is used only where it adds at most 510 high parts. It then holds at most
$510 \cdot 2^{22} < 2^{31}$. Longer sums use int64. In total, $2^{30} \le Z \le 2^{48}$.

The other sums have fixed lengths. Each linear level sum is at most $3 \cdot 2^{14} K$. This is below $2^{31}$ for
$K \le 43{,}690$. The largest $K$ in our models is 29,568. The four levels combine in int64, below $2^{52}$. Tensor
cores accumulate in int32, and a whole score does not fit in 32 bits. A score therefore uses two int32 accumulators,
each holding two adjacent levels: $2^8 A_0 + A_1$ and $2^8 A_2 + A_3$. Each stays below $2^{31}$, and the two combine
exactly in int64. No partial value exceeds
$D(2^{23} - 2^{15})$. At $D = 256$, this is 2,139,095,040. It is below $2^{31}$, and it is attained. The norms' squares are summed in int64 limbs. Each limb sum is below $2^{53}$ up to a hidden size of
8,192, our largest.

\begin{table}[t]
  \centering\footnotesize
  \setlength{\tabcolsep}{3pt}
  \begin{tabular*}{\columnwidth}{@{\extracolsep{\fill}}llll@{}}
    \toprule
    Sum                                & Width           & Bound                                  & Limit             \\
    \midrule
    Linear level sum $A_\ell$          & int32           & $3 \cdot 2^{14} K < 2^{31}$            & $K \le 43{,}690$  \\
    Linear combination                 & int64           & $2^{36} K < 2^{52}$                    &                   \\
    Attention score                    & int32           & $D(2^{23} - 2^{15}) < 2^{31}$          & $D \le 256$       \\
    Normalizer $Z$                     & int32/64        & $< 2^{31}$; total $\le 2^{48}$          & 510; $2^{18}$ keys \\
    Probability $\times$ value         & int32/64        & $< 2^{31}$; total $< 2^{63}$           & $2^{15}$; $2^{18}$ keys \\
    Sum of squares (norms)             & int64 limbs     & $< 2^{53}$ per limb                    & hidden 8,192      \\
    \bottomrule
  \end{tabular*}
  \caption{Integer sums of the canonical function: accumulator width, bound (per int32 accumulator; total), and the
    limit that keeps it (terms or keys per int32 accumulator; keys in total).}
  \label{tab:accumulators}
\end{table}

\subsection{Scope}\label{app:spec-scope}

The function is defined for the models and inputs of a profile. A model's inner dimension is at most 43,690. Its head
dimension is at most 256. Its weight row exponents lie between $-92$ and 148. Its query row exponents are at most 59.
This keeps every score finite. KV rows satisfy P\textsubscript{KV} (\cref{sec:kv}). A model outside these limits is not
admitted.

The context is at most $2^{18}$ keys. It is also at most the RoPE table length minus 320. On our models this is
130,816 keys (40,640 for the mixture-of-experts model). An input that would exceed this limit is invalid.

Before serving, each GPU and toolchain pair passes kernel gates against an exact reference, with 0 differing elements.

\section{Choosing the Function's Precision}\label{app:precision}

\sysname's canonical function decomposes each weight row into three int8 digits and quantizes attention probabilities onto a 30-bit integer
grid (\cref{sec:arithmetic}).
Bitwise exactness across GPUs does not depend on these specific bit widths. It follows from associative integer summation, so fewer
digits or a coarser probability grid would be faster to compute and remain equally exact.
Indeed, we implemented three lower-precision variants and verified that the two cheapest are bitwise identical across GPUs.
The two-digit function is identical across L4, H100, and B200 GPUs on Llama-3.1-8B, Qwen3-8B, and Qwen3-30B-A3B. It is also identical
across H100 and B200 on models up to 72B parameters, and under tensor parallelism. The one-digit function is identical across an L4 and an
H100 on Llama-3.1-8B.
Instead, these bit widths decide which model the function computes. We measure it against the Hugging Face Transformers fp32 reference of
\cref{claim:accuracy}. This section
shows why both the three-digit weight decomposition and the 30-bit attention grid are necessary to preserve fp32 model behavior.

\subsection{Four Exact Functions}\label{app:precision-functions}

All four functions share the same architecture. Each has integer linear layers on int8 tensor cores,
exact integer attention reductions, explicitly rounded IEEE~754 scalar operations, and hash-pinned RoPE tables. They differ only in the
precision of the linear layers and of the attention probability grid.
\sysname's canonical function rounds each row of weights and of activations to three int8 digits on a grid of step $2^{e_\mathrm{row}-22}$.
It evaluates eight int8 matrix products per linear layer and represents attention probabilities on a 30-bit integer grid. The \emph{two-digit
  function} rounds each row of weights to two int8 digits on a grid of step $2^{e_\mathrm{row}-14}$. It evaluates five int8
products per linear layer and represents attention probabilities on a 22-bit grid. The \emph{22-bit function} retains the three weight
digits and eight matrix products of \sysname's canonical function, but uses the 22-bit attention probability grid. The \emph{one-digit
  function} retains the 30-bit attention grid. It is the only one that also coarsens the activations.
It rounds each row of weights and of activations to a single int8 digit on a grid of step $2^{e_\mathrm{row}-6}$, so each linear layer is
one int8 matrix product.

\subsection{What Precision Buys}\label{app:precision-fidelity}

Two weight digits already compute another model. A two-digit row represents a bf16 weight exactly only when the weight is at least
$2^{-6}$ of the row's maximum. Smaller weights are rounded. The two-digit function therefore computes an exact version of a requantized
model, not the released bf16 weights. On dense models the effect is small. The two-digit function changes no benchmark answer. But on
Qwen2.5-7B, its median letter-logit distance from the fp32 reference is $2.1 \cdot 10^{-3}$, against $1.2 \cdot 10^{-4}$ for \sysname's
canonical function. On a mixture-of-experts model, the rounding also perturbs the router logits. On Qwen3-30B-A3B, the median distance of
the two-digit function is 0.24. Only 135 of 200 GSM8K generations match the fp32 reference. \sysname's canonical function is at
$1.4 \cdot 10^{-4}$ and matches 198 of 200. The fp32 reference matches itself no better under a different batch size.

One digit for weights and activations moves much further from the fp32 reference. Activation rows contain outliers. At the input of
the MLP down-projection, a typical row's largest entry is 44--1,170$\times$ its median entry. So 34--95\% of the entries round to zero.
The one-digit function is still exact. On Llama-3.1-8B, an L4 and an H100 produce the same 4,096 logit-row hashes and tokens. A CPU
reference recomputes 2,560 of those rows and matches both. But on Llama-3.1-8B, Qwen2.5-7B, and Qwen2.5-32B, the one-digit function
changes 7.1--17.9\% of MMLU answers and 13.5--18.5\% of GSM8K answers. Int8 quantization usually scales each row so that its largest
entry maps to 127. This scaling helps but does not close the gap. The scaled function still changes 2.8--8.3\% of MMLU answers on the
same three models. Stock bf16 vLLM changes 0.2--1.3\%, and \sysname's canonical function changes none. REE's int8
mode~\cite{ortega2026ree} behaves the same way. On Qwen3-8B, it changes 8.4\% of MMLU answers (\cref{app:more}).

A 22-bit attention grid is too coarse at long context. The attention probability grid uses a fixed step size, but individual attention
weights scale inversely with context length. Across 128k keys, probabilities average $2^{-17}$. This leaves only about 5 significant bits
on a 22-bit grid, versus 13 bits on a 30-bit grid. Across 64k--128k contexts, the 22-bit function changes 0 of 440 benchmark answers and matches 437 of 440 generations.
Yet its logit distance from the fp32 reference is 219--384$\times$ the reference's own noise floor. The floor is the distance between
the reference at batch size 1 and at batch size 64. A 30-bit grid brings the distance down to 2.3--3.7$\times$ the floor, and all 440
generations match.

\subsection{What Precision Costs}\label{app:precision-cost}

\begin{table}[t]
  \centering\small
  \setlength{\tabcolsep}{3pt}
  \begin{tabular*}{\columnwidth}{@{\extracolsep{\fill}}lcc@{}}
    \toprule
    & Two digits         & \sysname          \\
    \midrule
    Decode, batch 1, $\times$ stock     & 1.36--1.46         & 1.45--1.55         \\
    First token, batch 1, $\times$ stock & 3.65--4.41        & 5.5--6.5           \\
    Offline slowdown vs.\ stock & 2.8--4.6           & 3.8--6.5           \\
    Linear layer, 1k+ rows, $\times$ bf16 & 3.3--3.7        & 5.1--6.1           \\
    \bottomrule
  \end{tabular*}
  \caption{Performance cost of the third weight digit for Llama-3.1-8B on one H100. Each column is normalized to stock vLLM on its own
    instance. The 22-bit function uses the same three-digit linear layers as \sysname's canonical function.}
  \label{tab:e5-e8p}
\end{table}

Nearly all of the additional compute cost comes from the third weight digit, which the 22-bit function shares with \sysname's canonical
function. It means eight int8 matrix products per linear layer instead of five. The theoretical tensor-core arithmetic cost rises from
2.5$\times$ to 4$\times$ a single bf16 product. The measured kernel runtime rises from 3.3--3.7$\times$ to 5.1--6.1$\times$
(\cref{tab:e5-e8p}). Widening the attention grid from 22 to 30 bits costs little at short context. With matched tile sizes on an H100, it adds
1--4\% to single-request decode latency and 1--6\% to time to first token on 1k--8k prompts. At 64k--128k contexts, it adds 7--10\% and
15--19\%. The bf16 weights are decomposed into int8 digits on the fly, in GPU registers, so the
expanded weights are never stored in memory. This decomposition accounts for 4--7\% of execution time on large linear layers.
A single digit removes most of the linear-layer cost. On one instance, it cuts time to first token from 5.5--6.5$\times$ stock to
2.2--3.4$\times$. Decode mostly reads weights, so it gains only 7--8\%.

\subsection{Precision Is Part of the Specification}\label{app:precision-choice}

\sysname's servers agree on a specification, and the function's precision is part of it. The session identifier binds the model
identifier and the version of the function (\cref{sec:thresholds}). Every certificate carries the session identifier. The protocol checks
only that $f+1$ statements match. It never inspects how the function computes them. A client that needs the released bf16 weights binds
the canonical function. A client that does not can bind the one- or two-digit function instead. \sysname then certifies the requantized
model that this function computes. A third party reads the function's version in the certificate and decides whether to rely on it.

\section{Protocol Details}\label{app:protocol}

This section specifies the protocol rules executed by each role in \cref{sec:protocol}: the server (rules S1 to S5), the client
(C1 to C5), and the judge (J1 to J4). \Cref{app:proofs} proves the protocol's guarantees with respect to
these rules, and \cref{tab:notation} summarizes our notation.

\subsection{Sessions, Steps, and Certificates}\label{app:protocol-sessions}

A session identifier $s$ binds the client's public key, a monotonic session counter, and the execution profile (the model
and canonical function version $F$). Step $k$ of session $s$ takes a client-signed input $x$ specifying the sampling temperature $T$ and
the maximum number of new tokens; $r_{-1}$ denotes the Merkle root of the empty KV cache. The \emph{binding message} for step $k$ is
$b_k = (s, k, H(x), L_{k-1}, r_{k-1})$, which commits to both the step's input and the prior KV state. Each server
signs a threshold signature \emph{share} over $b_k$; any $t$ valid shares reconstruct the unique threshold signature $\sigma_k$, whereas
fewer than $t$ shares reveal nothing about it. A \emph{statement} is a server's signature
over $(s, k, \sigma_k, y, L_k, r_k)$, where $y$ denotes the generated tokens. The step's \emph{certificate} $C_k$ comprises $b_k$, $t$ valid
shares over $b_k$ with their signer identifiers, and $f+1$ signatures on a common statement. The session's \emph{chain} is the ordered sequence of its inputs,
generated tokens, and step certificates.

\para{Choosing $f$ and $u$} A single deployment of $n$ servers can trade Byzantine fault tolerance $f$ against crash/stall tolerance $u$: for example, at $n = 10$,
\sysname can be configured for $(f,u) = (1,4)$, $(2,3)$, or $(3,3)$ (\cref{sec:eval-committee}), while a four-server pool that does not need to stay live when a node is unreachable can run $(2,0)$, where all four servers must contribute threshold shares and three statements must match
(\cref{tab:deployment-full}).

\subsection{Server Rules}\label{app:protocol-server}

Each server maintains on stable storage the highest step $\mathit{hw}(s)$ for which it has signed a share in each active session $s$ along with that step's binding message, as well as the set of closed sessions for each client.
\begin{enumerate}[leftmargin=*, nosep, label=\textbf{S\arabic*.}]
  \item \emph{Sign a share.} Upon receiving a binding request for $b_k$ with prior certificate $C_{k-1}$ (omitted at $k = 0$): verify the client's
        signature under the public key named in $s$, check that $s$ is not closed, and verify $C_{k-1}$, confirming that its statement carries
        $L_{k-1}$ and $r_{k-1}$. If $k > \mathit{hw}(s)$, persist $\mathit{hw}(s) \gets k$ and $b_k$ to stable storage before returning a
        threshold share over $b_k$. If $k = \mathit{hw}(s)$ and $b_k$ matches the persisted message, return the same share;
        otherwise refuse. Writing to stable storage before responding prevents a server that crashes and recovers from signing shares for two conflicting
        binding messages at the same step.
  \item \emph{Obtain the state.} Upon receiving an execution request $(b_k, x, \sigma_k)$ with $C_{k-1}$: verify $\sigma_k$ over
        $b_k$, check that $b_k$ contains $H(x)$, and verify $C_{k-1}$; checking $H(x)$ prevents a Byzantine client from tricking a non-Byzantine
        server into computing and signing over an input not bound by $\sigma_k$. If the server does not already hold the KV
        cache for step $k-1$, it fetches the missing blocks from the signers of $C_{k-1}$, verifying each received block
        against Merkle root $r_{k-1}$ and predicate P\textsubscript{KV}. If all signers of $C_{k-1}$ are unresponsive (e.g., due to crashes when $u > f$),
        the server requests the session's certified chain from the client and replays it from the empty KV cache, verifying each intermediate root
        against its certificate and P\textsubscript{KV}.
        \begin{table}[t]
          \centering\small
          \begin{tabular*}{\columnwidth}{@{\extracolsep{\fill}}l p{0.75\columnwidth}@{}}
            \toprule
            $n$, $f$, $u$ & servers; Byzantine fault bound; total fault bound (\cref{sec:model}) \\
            $t$ & threshold signature reconstruction bound, $\lceil (n+f+1)/2 \rceil$ \\
            $F$, $H$ & \sysname's canonical function; collision-resistant hash function \\
            $s$, $k$, $x$ & session identifier; step index; client-signed step input \\
            $L_k$, $r_k$ & sequence length and Merkle root of the KV cache after step $k$ \\
            P\textsubscript{KV} & range validity predicate on a KV cache block (\cref{sec:kv}) \\
            $b_k$, $\sigma_k$ & binding message for step $k$; its reconstructed threshold signature \\
            $C_k$ & certificate for step $k$ \\
            $\mathit{hw}(s)$ & highest step of session $s$ for which a server has signed a share \\
            $A$, $m$, $p$ & queried servers for a step; maximum matching statements received; queried servers still pending \\
            \bottomrule
          \end{tabular*}
          \caption{Notation used in the protocol specification.}
          \label{tab:notation}
        \end{table}
  \item \emph{Execute.} When selected as executor: evaluate the step using $F$ under sampling noise $H(\sigma_k)$, using any generation strategy whose released tokens match
        $F$ (\cref{sec:owner-strategies}), and return the generated tokens and signed statement.
  \item \emph{Verify.} When selected as verifier, upon receiving the executor's tokens: replay them in a single pass. If all tokens and the resulting KV root
        match, sign the same statement. If any token or the root differs, if the token count is invalid, or if
        the executor is unresponsive, complete the remaining generation for the step using $F$ and sign the resulting statement. By rules S2 through S4,
        a non-Byzantine server signs at most one statement per $\sigma_k$.
  \item \emph{Close.} Upon receiving a close request for session $s$ signed by its client: persist $s$ as closed on stable storage, send an acknowledgment, and only then garbage-collect
        the session's per-step state; thereafter, reject all binding requests for $s$. Persisting the closed status before deleting $\mathit{hw}(s)$
        prevents a server that crashes and recovers from re-opening $s$ and signing a second binding message for an earlier step. To bound storage overhead, each server maintains a per-client counter
        watermark below which all sessions are closed, along with a sparse set of closed session counters above the watermark.
\end{enumerate}

\subsection{Client Rules}\label{app:protocol-client}

To execute step $k$ given prior certificate $C_{k-1}$:
\begin{enumerate}[leftmargin=*, nosep, label=\textbf{C\arabic*.}]
  \item \emph{Bind.} Broadcast the signed input $x$ and $C_{k-1}$ to all $n$ servers. Verify each returned threshold share upon arrival and
        combine the first $t$ valid shares into $\sigma_k$.
  \item \emph{Ask.} Send $(b_k, x, \sigma_k)$ and $C_{k-1}$ to one executor and $f$ verifiers, and forward the
        executor's generated tokens to all active verifiers (including any queried later). Provide
        the session's certified chain to any server that requests it for state replay.
  \item \emph{Re-ask.} Whenever the statements received so far plus the responses still pending can no longer yield $f+1$ matching
        statements, query enough additional servers to cover the shortfall. Formally, let $A$ denote the set of servers queried so far for step $k$, $m$
        the maximum count of matching statements received, and $p$ the number of servers in $A$ that have neither replied nor
        timed out. Whenever $m + p < f+1$, query $\min(f+1-m-p,\, n-|A|)$ additional servers outside $A$ as verifiers. Each server is
        queried at most once per step, and late responses from timed-out servers are still counted.
  \item \emph{Certify.} Once $m = f+1$ matching statements are collected, assemble $C_k$ from $b_k$, the $t$ threshold shares, and the $f+1$ matching statements. Append $x$,
        the output tokens, and $C_k$ to the session's chain, and retain all other received statements as audit evidence.
  \item \emph{Close.} Upon completing the session, broadcast a signed session-close message to all $n$ servers.
\end{enumerate}

\subsection{The Judge}\label{app:protocol-judge}

The judge is a stateless verification function rather than a dedicated server: any auditor, client, server, or relying third party
can execute it using only the participants' public keys and the canonical function $F$. After verifying all message signatures, threshold shares, and $\sigma$,
the judge convicts a server when presented with evidence of any of four fault types:
\begin{enumerate}[leftmargin=*, nosep, label=\textbf{J\arabic*.}]
  \item \emph{Two shares:} two valid threshold shares signed by the same server over distinct binding messages for the same session and step.
  \item \emph{Two statements:} two valid statements signed by the same server under the same $\sigma$ with different outputs.
  \item \emph{Malformed state:} a statement signed by the server under $\sigma$, the binding message for $\sigma$, and a KV
        block with a valid Merkle proof against
        the prior root $r_{k-1}$ named in $\sigma$ such that the block violates P\textsubscript{KV}.
  \item \emph{Wrong statement:} a statement signed by the server under $\sigma$, the binding message for $\sigma$, the input
        $x$ matching the hash in $\sigma$,
        and a prior KV cache matching the root $r_{k-1}$ named in $\sigma$ and satisfying P\textsubscript{KV},
        such that evaluating $F$ on that KV cache, $x$, and $H(\sigma)$ produces a different statement. The prior KV cache may be
        supplied from a verified checkpoint or reconstructed by replaying the session's certified chain.
\end{enumerate}
\noindent Any pair of conflicting certificates for the same step automatically yields a conviction: if both certificates share the same $\sigma$,
rule J4 convicts the signers of the statement that disagrees with $F$; if they carry distinct $\sigma$ values, both binding messages collected $t$ shares, so quorum intersection guarantees that
at least $2t-n \geq f+1$ servers signed shares for both and are convicted by rule J1, voiding the step.

\subsection{Byzantine Clients}\label{app:protocol-byzantine}

The three safety guarantees assume nothing about the client. They hold even when the client
is Byzantine and colludes with the Byzantine servers. Only Completion requires a correct client, since the client
drives its own session and a client that stops stalls only its own sessions. Each avenue of client misbehavior
within a step is stopped by a corresponding safety guarantee. First, if a Byzantine client submits two inputs for a
single step to keep the output it prefers, Unbiasability ensures that at most one input is ever bound (the client
may bind none and stall itself). Second, if a client asks additional servers or picks the servers it likes hoping
for another output, Integrity ensures that every certificate carries the canonical function's output, and
Unbiasability that the bound input fixes the sampling noise whichever servers answer. Third, if a client attempts to
frame a correct server, Accountability ensures that a conviction rests solely on the server's own signatures. What
remains to a Byzantine client is to abandon its own sessions, to use the capacity admitted to it (which is bounded,
\cref{sec:model}), and to choose which of its certificates it shows, which we discuss next.

\subsection{Sampling across Sessions}\label{app:protocol-sessions-sampling}

Unbiasability applies to each step of a single session. Because the client names its
own sessions and each new session draws fresh sampling noise, at $T > 0$ a client can open several sessions with
the same input, obtain one certified output per session, and show only the certificate it prefers. Each certified
output is nonetheless a correct sample of the model on that input, because Integrity holds in every session: the
client obtains nothing the model would not produce, and chooses among samples just as any user of a sampling model
does by asking again. At $T = 0$ the client gains nothing, because the output is a function of the input and the
state alone.

Selecting among sessions becomes an attack only when a third party treats one certificate as
\emph{the} answer of the model at $T > 0$, as a prediction market that settles on a model's verdict does
(\cref{sec:intro}). Such a relying party defends itself by fixing the session identifier before the session starts
and accepting only certificates under that identifier (or by requiring $T = 0$). Within one session every step has
at most one bound input and one sampling noise value, hence one output, which leaves nothing to choose.

\sysname does not prevent a client from selecting among sessions. Counting the sessions that a client opened
requires no consensus among the servers, because servers can keep a record per client in the same way that
FastPay~\cite{baudet2020fastpay} orders each account's transfers. Specifically, every session that a client binds
has $t$ signers, so any $n-u$ servers include a correct server that signed its binding. However, such a record
counts the sessions of one key only, and a client that uses several keys escapes it. For this reason, \sysname
offers no such count, and the relying parties that care commit to the session identifier beforehand. Ordering every
step with consensus instead buys a global order of all steps, which none of \sysname's guarantees needs. To measure
what this order would cost, we ran the strongest consensus-based version of
\sysname, in which Mysticeti~\cite{babel2025mysticeti} orders every step's client-signed request, on four H100 servers
in three areas (closed loop, 64 sessions of 4 steps, 8 in flight). In three paired runs, its median step took 0.779,
0.778, and 0.768\,s against 0.646, 0.684, and 0.660\,s for \sysname, 14--21\% slower, and it saturated at about
the same throughput (231.0 against 227.7 tokens/s), with no mismatch and no conviction in any run.

\section{Proofs}\label{app:proofs}

This section proves the optimality of the signing threshold (\cref{sec:protocol}) and the four protocol guarantees of
\cref{sec:guarantees}. For
each property, we state the result, explain the proof intuition, and summarize what our Lean~4 development~\cite{moura2021lean4,artifact}
mechanizes. All proofs are mechanized without timing assumptions. Auditing the formalization requires inspecting only the protocol model
and theorem statements (1.1k lines of Lean); the Lean kernel checks the 1.1k lines of proof scripts. We also instantiate every theorem on concrete deployments, including our 10-server configuration: the threshold bound and
Completion at $(f,u) = (1,4)$, $(2,3)$, and $(3,3)$ (together with a concrete one-step execution trace at $(1,4)$ that satisfies all hypotheses of
Completion with three crashed servers and one Byzantine server), and the three safety theorems at $f = 3$.

\para{How the proofs were written} We wrote and reviewed every line of the protocol model, theorem statements, and
satisfiability witnesses, and froze those files so that the build script rejects any modification to them.
Claude Code then generated the proof scripts against the frozen
statements. Because the verification script runs Lean's kernel checker and rejects incomplete proofs
(\texttt{sorry}), non-standard axioms beyond Lean's three foundational axioms, or any mismatch with the frozen theorem types,
soundness depends only on the audited model and theorem
statements summarized below.

\para{Assumptions} Each theorem relies on a subset of the following assumptions. In all safety arguments, \emph{correct} means
non-Byzantine, so a correct server may crash and recover.
\begin{itemize}[leftmargin=*, nosep]
      \item \emph{Faults} (\cref{sec:model}), following UpRight~\cite{clement2009upright}: at most $f$ servers are Byzantine,
            and non-Byzantine servers preserve their stable storage across crashes. The safety theorems allow an arbitrary
            number of non-Byzantine servers to crash and recover any number of times, whereas Completion assumes at most $u$ faulty
            servers in total and counts any server that crashes toward $u$.
      \item \emph{Asynchrony} (\cref{sec:model}): messages between correct parties are eventually delivered, and each correct
            party eventually executes enabled local steps (replaying, computing, signing, and timing out
            unresponsive peers).
      \item \emph{Exactness} (\cref{sec:model}): every correct server, as well as the judge, computes \sysname's canonical
            function $F$ bit for bit; the empty KV cache satisfies P\textsubscript{KV}, and applying $F$ to any KV
            cache that satisfies P\textsubscript{KV} produces a KV cache that also satisfies P\textsubscript{KV}.
      \item \emph{Threshold signature}: $\sigma$ is a deterministic function of the binding message, can be reconstructed only after $t$ servers have
            signed shares over that message, and is distinct for distinct messages. Fewer than $t$
            shares leave $\sigma$ unpredictable, as in the threshold coin of Cachin et al.~\cite{cachin2000random}.
      \item \emph{Signatures and hashes}: digital signatures are unforgeable; the input hash and KV Merkle root
            are collision-resistant; and a block has a valid Merkle proof against a KV root if and only if it is the corresponding block
            of that KV cache.
\end{itemize}

\subsection{The Signing Threshold}\label{app:proof-thresholds}

\para{Result} $t = \lceil (n+f+1)/2 \rceil$ is the minimum signing threshold that satisfies both Unbiasability and Completion,
and such a threshold exists if and only if $n \geq 2u+f+1$, matching the UpRight resilience bound~\cite{clement2009upright}.

\para{Why it holds} Unbiasability requires any two quorums of $t$ servers to intersect in at least one correct server, which signs a share for at most
one binding message per step. Because two sets of size $t$ intersect in at least $2t-n$ servers, this holds if and only if
$2t - n \geq f+1$, or equivalently $t \geq \lceil (n+f+1)/2 \rceil$. Completion requires at least $t$ servers to remain available when up to $u$ servers
fail, requiring $t \leq n-u$. Because $n-u$ is an integer, both bounds hold simultaneously if and only if $\lceil (n+f+1)/2 \rceil \leq n-u$, which is equivalent to
$n \geq 2u+f+1$.

\para{What Lean proves} Lean proves both directions of the bound. Defining a threshold $t$ as \emph{safe} if any two subsets of $t$ servers share a correct
server and \emph{reachable} if $t \leq n-u$, a threshold that is both safe and reachable exists if and only if $n \geq 2u+f+1$; moreover,
$\lceil (n+f+1)/2 \rceil$ is safe, is a lower bound on every safe and reachable threshold, and
is itself reachable if and only if $n \geq 2u+f+1$.

\subsection{Integrity}\label{app:proof-integrity}

\para{Result} Every certificate for a step carries the output of the canonical function applied to the client's bound input, the
step's sampling noise, and the certified KV cache of the preceding step.

\para{Why it holds} Because a certificate contains $f+1$ signatures on a common statement and at most $f$ servers are Byzantine, at least one
signer is correct, and its signature cannot be forged. By rules S3 and S4, a correct server signs only a statement it computed using
$F$ on the input matching the hash in $\sigma$'s binding message (S2), under sampling noise $H(\sigma)$,
and starting from a KV cache verified against the prior root named in the binding message (S2). By Exactness, this statement equals
the output of $F$. Furthermore, because reconstructing $\sigma$ requires $t > f$ shares, at least one correct server signed a share after verifying the client's
signature and the previous certificate (S1), ensuring that the input was signed by the client and that the binding message names the root from
the previous certificate. By induction on the step index starting
from the empty KV cache, every certified KV cache equals the iterated output of $F$.

\para{What Lean proves} Assuming at most $f$ Byzantine servers, Exactness, collision-resistant hashes, the idealized threshold
signature, and non-Byzantine servers following rules S1 through S5, every certificate for a step carries $F$'s output for
the input, sampling noise, and prior KV cache committed in $\sigma$; that prior KV cache is empty at step 0 and equals the
KV cache certified at step $k-1$ for $k > 0$, matching the replay of $F$ from the empty KV cache across the session's
certified steps. Consequently, all certificates for a given step carry identical statements over an input signed by the client.

\subsection{Unbiasability}\label{app:proof-unbias}

\para{Result} Each step binds a single input and derives a single sampling noise; the bound input uniquely determines the noise, and neither the client nor any $f$
servers can predict the noise before the input is bound.

\para{Why it holds} A correct server signs shares for at most one binding message per step across crashes and recoveries: it persists the binding message to stable storage before releasing its share and rejects any conflicting message at that step (S1), and it persists
a session's closure before deleting the session's step record (S5) so that a closed session can never be reopened. If two distinct binding
messages for the same step both collected $t$ shares, their signer sets would intersect in at least $2t-n \geq f+1$ servers
(\cref{app:proof-thresholds}), including at least one correct server that would have signed both. Thus at most one binding message per step can collect
$t$ shares. Because that binding message commits to a single input hash and uniquely determines $\sigma$, the step has a unique $\sigma$ and a unique
sampling noise $H(\sigma)$. Reconstructing $\sigma$ requires $t$ shares, of which at least $t-f$ must come from correct servers that
refuse to sign any other binding message for that step, leaving at most $n-(t-f) < t$ other servers unable to bind a second input. Neither the client nor
any $f$ servers can therefore predict the noise before the input is committed.

\para{What Lean proves} Every correct server signs shares for at most one binding message per step, only on
requests that pass all validation checks, and never for a step below its persisted high-water mark across arbitrary crashes, recoveries, and session closures. With at
most $f$ Byzantine servers, at most one binding message per step collects $t$ shares, fixing a unique input,
$\sigma$, and sampling noise, and every bound message includes a share from at least one correct server. Unpredictability of $\sigma$ from fewer than $t$ shares
is modeled as an assumption.

\subsection{Accountability}\label{app:proof-account}

\para{Result} Any server that signs a statement that no correct server would sign, or that equivocates, can be convicted via
a third-party verifiable proof given the step's starting KV cache, which can be reconstructed by replaying the session's certified chain up to the first faulty step; no correct server is ever
convicted, regardless of the number of Byzantine servers.

\para{Why it holds} The judge convicts a server only on the basis of messages bearing that server's own unforgeable signature (rules J1 through J4)
that violate the protocol invariants of a correct server. A correct server signs shares for at most one binding message per step
(\cref{app:proof-unbias}) and signs at most one statement per $\sigma$ (even if it re-executes a step after a
crash, Exactness guarantees that it produces the identical statement). It verifies every fetched KV block against P\textsubscript{KV} (S2), and
all blocks produced by $F$ satisfy P\textsubscript{KV}. Finally, every statement it signs equals the output of $F$, matching the judge's re-execution. Collision-resistant hashes and Merkle
proofs bind every piece of audit evidence to the server's signed messages, independent of how many servers are Byzantine.

Conversely, every form of commission fault produces verifiable evidence. Equivocating shares or statements convict the signer
directly (J1, J2). Given the step's starting KV cache, re-running $F$ convicts any server that signed a statement
disagreeing with $F$ (J4) or signed over a prior KV block failing P\textsubscript{KV} (J3). If two conflicting certificates for the same step use distinct
$\sigma$ values, quorum intersection guarantees at least $2t-n \geq f+1$ common share signers, each convicted by its pair of shares (J1). Given only the
session's chain of certificates, the judge replays $F$ from the empty KV cache, either reconstructing the entire chain or convicting the signers of
the first certificate whose statement diverges from $F$.

\para{What Lean proves} Lean proves both non-frameability and completeness of conviction. First, for any number of Byzantine servers, assuming
Exactness, collision-resistant hashes, unforgeable signatures, and sound Merkle proofs, the judge never convicts a correct
server. Second, given a step's starting KV cache,
the judge convicts every signer of two shares at the same step, two statements under the same $\sigma$, or a statement
whose starting KV cache violates P\textsubscript{KV} or whose output differs from $F$; moreover, any two distinct binding
messages for the same step that each collect $t$ shares convict at least $f+1$ servers. Given
only a certified session chain, replay from the empty KV cache either reconstructs every step (which always holds when at most $f$ servers are Byzantine)
or convicts every signer of the first step whose certified statement disagrees with $F$.

\subsection{Completion}\label{app:completion}

\para{Result} Every step initiated by a correct client is eventually certified when at most $u$ servers are faulty, at most $f$ of
which are Byzantine, and $n \geq 2u+f+1$. Furthermore, each step is executed by at most $f+1$ servers plus the faulty servers and any correct
servers timed out by the client.

\para{Why it holds} The proof proceeds in four stages. \emph{1. Input binding completes.} Because $n-u$ is an integer, $t \leq n-u$ holds if and only if $n \geq 2u+f+1$ (the sole point where
Completion requires the full $2u+f+1$ bound), ensuring that at least $t$ servers are correct and responsive. A correct server rejects a binding request only
if the client signature is invalid, the session is closed, the step index is below its high-water mark, a conflicting message was already bound at that step, or the prior certificate is invalid (S1). None of these occurs for a
correct client, so the client eventually collects $t$ valid shares and reconstructs $\sigma$.

\emph{2. Every queried correct server obtains the prior state.} A queried server fetches the KV cache blocks from the signers of the
previous certificate and checks each block against the certified root and P\textsubscript{KV} (S2), so faulty signers can delay
fetching but cannot inject invalid state. If all signers of the previous certificate are unresponsive (which can occur when $u > f$ and all $f+1$ signers crash),
the server falls back to replaying the client's certified chain from the empty KV cache. Because each prior certificate has $f+1$ signers including at least one correct server, every
certified root along the chain was produced by $F$, so replay deterministically reconstructs the required KV cache.

\emph{3. Correct servers produce identical statements.} Every queried correct server evaluates $F$ on the KV cache matching the root in $\sigma$ (which is unique by collision resistance)
using the bound input and sampling noise $H(\sigma)$. By Exactness, all queried correct servers sign the
exact same statement, whether acting as executor, as a verifier whose replay matches, or as a verifier that completes generation itself
after detecting a mismatch or a silent executor (S3 and S4). Any incorrect statement can accumulate at most $f$
signatures.

\emph{4. Re-querying collects $f+1$ matching statements.} The client queries additional servers whenever the statements received plus the requests still pending
can no longer reach $f+1$ matching statements, queries each server at most once, and retains late replies from timed-out servers (C3). Because every queried server
eventually replies or times out, the client continues querying new servers until a certificate is assembled, with
at least $n-u \geq f+1$ correct servers available in the committee whose matching replies are eventually delivered. Because all correct replies
match, each server queried beyond the initial $f+1$ corresponds to either a faulty server or a correct server that timed out early,
bounding total GPU work. The resulting certificate serves as $C_{k}$ for the next step, completing the induction.

\para{Why the rules are needed} Three protocol rules are specifically required for asynchronous liveness. Without history replay fallback (S2), at $(f,u) = (1,4)$ both
signers of a step's certificate could crash, leaving no server able to fetch the KV cache for the next step. Without verifiers completing generation upon a mismatch or timeout
(S4), a single silent executor would stall the step permanently because re-querying adds only verifiers. Without counting late responses from timed-out servers (C3), premature client timeouts
could discard valid responses from correct servers and prevent the client from reaching $f+1$ matching statements.

\para{What Lean proves} Assuming at most $u$ faulty servers (of which at most $f$ are Byzantine), $n \geq 2u+f+1$, Exactness, the
cryptographic assumptions, and asynchronous eventual delivery: every correct server signs a share for a correct client's binding message and signs $F$'s statement over the
committed KV cache (whether fetched or replayed) regardless of faulty server behavior. Once the client and correct
servers have completed their finitely many local steps and messages among them have been
delivered, at least $f+1$ servers return matching statements, forming a valid certificate that extends the session chain and enables the next
step. Total step executions are bounded by $f+1$ plus the number of faulty servers and prematurely timed-out correct servers, yielding at most $u+f+1$ executions when no correct server times out.

\section{Why Not Tolerance}\label{app:tolerance}

\begin{figure}[t]
  \centering
  \includegraphics[width=\figw]{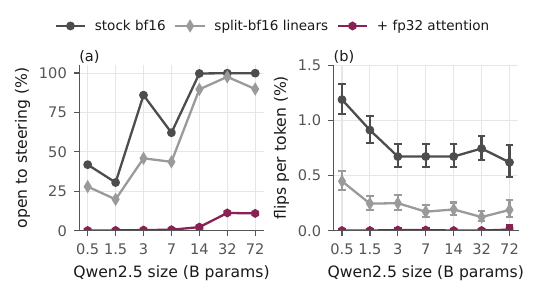}
  \caption{Tolerance-based verification on Qwen2.5 at 32k context (H100): (a) fraction of token positions where a Byzantine server can substitute an alternative token
    within the acceptance threshold; (b) fraction of tokens where honest decode and replay runs disagree (95\% CI).}
  \label{fig:tolerance}
\end{figure}

TAO, TOPLOC, and related tolerance-based schemes accept any token whose logit score lies within a numerical threshold of the verifier's top score
(\cref{sec:motivation}). To avoid false rejections among honest replicas, this threshold must exceed the maximum score discrepancy that two honest executions can produce; however, a Byzantine server is then free to select any token whose score falls within that threshold. \Cref{fig:tolerance} quantifies
both quantities across Qwen2.5 models from 0.5B to 72B parameters at 32k context on H100 GPUs. We set the acceptance threshold to twice the maximum score
discrepancy observed between two honest runs on the same GPUs, namely a sequential decode and a prefill replay of the same tokens ($2\eta_R$). Alongside stock
bf16, we evaluate two higher-precision floating-point variants designed to reduce honest drift and tighten the threshold: the first splits the
activations of every linear layer into two bf16 components, multiplies both on tensor cores, and accumulates in fp32;
the second additionally executes attention in fp32. Neither variant uses exact integer reductions.

Under stock bf16, a Byzantine server can substitute an alternative token at 42\% of token positions on the 0.5B model and at over 99\% of positions on models of
14B and larger (\cref{fig:tolerance}a). Splitting linear layers into two bf16 parts leaves most of this vulnerability intact (28\% at 0.5B and 90--98\% from 14B upward)
because attention still rounds in bf16. Running attention in fp32 as well reduces the manipulable positions to 0.02\% at 0.5B, but exposure still grows with
model depth and scale, reaching 11\% at 32B and 72B. Because these percentages measure per-token manipulability, at each vulnerable position
the adversary can steer the trajectory of all subsequent tokens, so an 11\% per-token rate permits roughly 110 adversarial interventions per
1,000 generated tokens. By contrast, the two honest runs disagree on only 0.6--1.2\% of tokens under stock bf16,
and on at most a single token per model size with fp32 attention (\cref{fig:tolerance}b). A tolerance threshold wide enough for worst-case honest drift therefore gives an
adversary orders of magnitude more leeway than honest runs typically exhibit, leaving roughly one in ten positions manipulable at 32B even under the tightest floating-point recipe. An
exact integer function eliminates this trade-off: even the two-digit function (\cref{app:precision}) leaves zero positions open to manipulation and exhibits zero honest
disagreements across all tested pairs.

Moreover, while tolerance-based schemes retain stock floating-point execution (whose speed \cref{sec:eval-owner} compares to our
canonical function), they forfeit stateful session handoff: because honest servers no longer hold identical KV
caches, there is no canonical Merkle root to certify and no authenticated state from which another server can resume.

\section{Verifier-Pool Economics}\label{app:pool}

\begin{figure}[t]
  \centering
  \includegraphics[width=\figw]{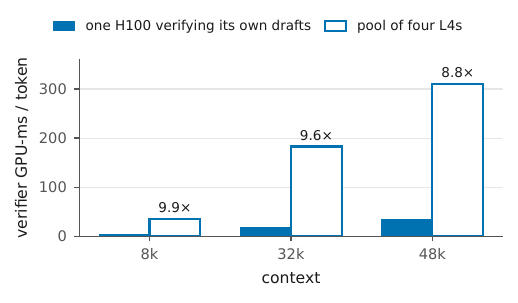}
  \caption{Verifier GPU-ms per verified token on Qwen2.5-7B for an H100 self-verifier (measured on an idle GPU) versus a pool of four L4 verifiers checking the H100's output. Bar labels indicate the ratio.}
  \label{fig:pool}
\end{figure}

\begin{figure}[t]
  \centering
  \includegraphics[width=\figw]{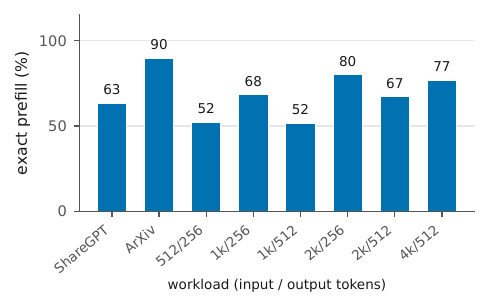}
  \caption{Fraction of \sysdraft self-verifier execution time spent in exact prefill across workloads on one H100 (Llama-3.1-8B).}
  \label{fig:throughput}
\end{figure}

Because verification is a single prefill-shaped pass whose output is invariant to context chunking (\cref{sec:arithmetic}), verifiers do not need to run on the same GPU tier as the executor: a provider can offload verification to spare capacity on lower-cost GPUs, provided their price per token is lower. In particular, four L4 GPUs can verify an H100 generator bit for bit. When we pair an
H100 executor with a pool of four L4 verifiers on Qwen2.5-7B, the L4 pool verifies all 147,456 generated tokens
(including the H100's self-verification checks) with zero mismatches. Using untuned L4 kernels for this model, the L4 pool consumes 35.1, 182.8,
and 310.0 GPU-ms per verified token at 8k, 32k, and 48k contexts, or 8.8--9.9$\times$ the GPU time that the H100 spends verifying its own drafts
(\cref{fig:pool}). Network transfer accounts for only 0.07--0.14\% of verifier wall time; the dominant cost in a heterogeneous pool is verifier GPU compute during exact
prefill, which represents 52--90\% of self-verification time (\cref{fig:throughput}). Offline, \sysdraft delivers 0.095--0.18$\times$ stock per GPU across
the eight workloads, less than \sysexact on every one, because its self-verifier is saturated and spends 52--90\% of
its time in exact prefill.
 \Cref{tab:pools} reports the full latency, throughput, and dollar cost breakdown across four-server mixed and homogeneous
pools. At rental prices, four L4s certify a 1k token for
53\% less than four H100s, and an 8k token for 41\% more.

\begin{figure}[t]
  \centering
  \includegraphics[width=\figw]{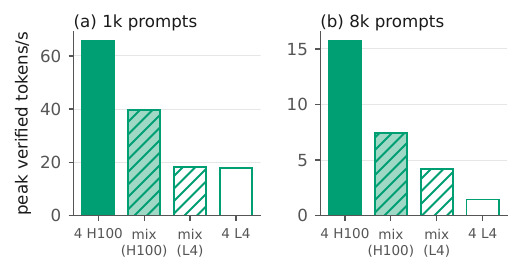}
  \caption{Peak throughput of four-server pools at $f = 1$ (Llama-3.1-8B, \sysexact): four H100s; two H100s and
    two L4s (mix, with the executor's GPU in parentheses); and four L4s. H100s in Iowa and Virginia, L4s in Toronto.}
  \label{fig:gpumix}
\end{figure}

\para{Mixing GPU types} Since any server can check any other, an operator may mix GPU types, and
what a cheaper GPU buys depends on its role (\cref{fig:gpumix}). On four-server pools at $f = 1$, with its executor
on an H100, a pool of two H100s and two L4s certifies the same exact tokens as four H100s, at more than half their
throughput with 1k-token prompts (39.6 against 65.8 verified tokens/s) and less than half with 8k-token prompts
(7.43 against 15.8), where its L4 verifiers become the bottleneck. With the executor on an L4, the same pool
certifies about as many tokens as four L4s at 1k (18.2 against 18.0). Roles matter as much on 10 servers: with every verifier
on an H100, the 10-server pool of \cref{fig:scaling-n} certifies at least 99.1 and 19.1 verified tokens/s at 1k and 8k,
against 57.6 and 9.20 when verifiers rotate over every server.

\begin{table}[t]
  \centering\small\setlength{\tabcolsep}{2pt}
  \begin{tabular*}{\columnwidth}{@{\extracolsep{\fill}}llccccc@{}}
    \toprule
    Pool               & Exec.    & Context & p50 / p99 (s)     & Tok/s & GPU-ms & \$/M \\
    \midrule
    \multicolumn{7}{@{}l}{\emph{\sysname}} \\
    2 H100 + 2 L4      & H100     & 1k      & 0.98 / 3.86       & 39.6  & 101    & 55.4 \\
    2 H100 + 2 L4      & H100     & 8k      & 1.18 / 31.7       & 7.43  & 538    & 295 \\
    2 H100 + 2 L4      & L4       & 1k      & 3.36 / 8.81       & 18.2  & 220    & 121 \\
    2 H100 + 2 L4      & L4       & 8k      & 3.95 / 49.3       & 4.18  & 957    & 525 \\
    4 H100             & H100     & 1k      & 0.69 / 1.49       & 65.8  & 61     & 59.3 \\
    4 H100             & H100     & 8k      & 0.77 / 10.5       & 15.8  & 254    & 247 \\
    4 L4               & L4       & 1k      & 3.71 / 11.1       & 18.0  & 222    & 28.0 \\
    4 L4               & L4       & 8k      & --$^\ddagger$     & 1.44  & 2{,}774 & 349 \\
    \midrule
    \multicolumn{7}{@{}l}{\emph{Committees running vLLM batch-invariant}} \\
    4 H100             & H100     & 1k      & 0.92 / 2.42       & 117.8 & 34     & 33.1 \\
    4 H100             & H100     & 8k      & 1.13 / 3.31       & 38.5  & 104    & 101 \\
    4 L4               & L4       & 1k      & 3.52 / 7.45       & 40.0  & 100    & 12.6 \\
    4 L4               & L4       & 8k      & 4.75 / 14.8       & 9.39  & 426    & 53.5 \\
    \bottomrule
  \end{tabular*}
  \caption{Detailed metrics corresponding to \cref{fig:gpumix} for four-server pools at $f = 1$ on
    Llama-3.1-8B: \sysname across mixed and homogeneous pools versus
    homogeneous committees running vLLM batch-invariant, whose replicas frequently disagree.
    Step latency is reported at the lowest offered load and throughput (Tok/s) at saturation; GPU-ms per verified token multiplies total pool
    GPUs by wall time; cost per million verified tokens (\$/M) prices an H100 at \$3.50/h and an L4
    at \$0.4525/h. Because pools were deployed across different cloud regions, their WAN latencies are not directly
    comparable. Sessions open with a 1k- or 8k-token prompt and each step returns at most 32 tokens, counting each
    session's first step, whose exact prefill dominates; \cref{fig:latency-throughput} counts 200-token steps after
    each session's first, hence its far higher tokens/s. $^\ddagger$The lowest offered load already exceeds this pool's saturation knee.}
  \label{tab:pools}
\end{table}

\section{Measurements behind Sections 2 and 5}\label{app:more}

This section provides the detailed measurements supporting \cref{sec:motivation,sec:evaluation}, organized in the
order of those sections.

\subsection{Divergence}\label{app:divergence}

\begin{figure}[t]
  \centering
  \includegraphics[width=0.93\columnwidth]{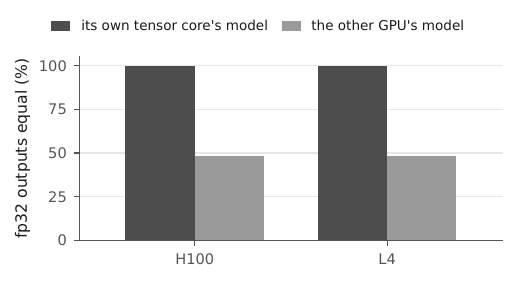}
  \caption{Single bf16 matrix multiplication on an H100 and an L4: fraction of 7,680 fp32 outputs matching a bit-accurate
    hardware model of the GPU's own tensor core versus matching the other GPU.}
  \label{fig:mma}
\end{figure}

On a dual-H100 node, stock vLLM generates 512 tokens across 16 requests at 8k and 32k contexts
(Qwen2.5-7B-Instruct, vLLM 0.11, temperature 1 with committed noise). Compared to an isolated baseline run,
the median token index of first divergence is 76.5--169 under continuous batching, 52.5--130 with a warm prefix cache, and
46--81.5 under tensor parallelism across both GPUs (\cref{sec:motivation}); 14 to 16 of the 16 requests diverge in each
setting, whereas repeating the isolated baseline run reproduces all 16 sequences.

\Cref{tab:det-modes} reports the divergence counts behind \cref{sec:motivation} and the homogeneous committee
baseline of \cref{sec:evaluation}.

\begin{table}[t]
  \centering\footnotesize
  \setlength{\tabcolsep}{2pt}
  \begin{tabular*}{\columnwidth}{@{\extracolsep{\fill}}lcccc@{}}
    \toprule
                                    & \multicolumn{2}{c}{L4} & \multicolumn{2}{c}{H100}  \\
                                    & 1k         & 8k         & 1k          & 8k          \\
    \midrule
    \multicolumn{5}{@{}l}{\emph{Second host, each prompt alone: prompts that differ, of 16}} \\
    vLLM batch-inv.                 & 0          & 0          & 5           & 2           \\
    SGLang det.                     & 0          & 0          & 0           & 0           \\
    Stock vLLM                      & 7          & 3          & 2           & 6           \\
    \midrule
    \multicolumn{5}{@{}l}{\emph{Committee of four: verifier answers that disagree}}        \\
    vLLM batch-inv.                 & 92/2{,}046 & 35/1{,}154 & 287/2{,}232 & 325/2{,}004 \\
    \bottomrule
  \end{tabular*}
  \caption{Reproducibility of deterministic modes on identical GPU types (Llama-3.1-8B; vLLM 0.32.0, SGLang 0.5.23). Top: 32 generated tokens at temperature 1 with
    fixed seeds, compared against a first host running each prompt at batch size 1. Both H100 hosts run identical drivers, firmware, CPU models, and software images. Bottom: verifier disagreement rates in the
    homogeneous four-server committees of \cref{sec:evaluation}.}
  \label{tab:det-modes}
\end{table}

\Cref{fig:mma} compares a single bf16 matrix multiplication on an H100 and an L4 (\cref{sec:motivation}): each GPU's fp32 outputs
match a bit-accurate hardware model of its own tensor core on all 7,680 elements, whereas only 48.1\% of the outputs match between the two GPUs.

Rounding to bf16 amplifies the divergence between GPU types. For Qwen2.5-7B at 32k context, the relative $\ell_2$ distance between the residual streams of an H100 and an L4
after layer 13 is $3.6 \times 10^{-5}$ when intermediate bf16 rounding is disabled (\cref{sec:motivation}). Enabling bf16 rounding in attention alone increases this divergence by 174--220$\times$, rounding stored activations alone increases it by 410$\times$, and standard stock bf16 execution increases it by 516$\times$.

On a single H100, switching LLM-42's attention backend from FlashAttention~3 to
FlashInfer on Qwen2.5-7B produces identical sequences on only 1 of 64 prompts (\cref{sec:motivation}).

\subsection{Implementation and Setup}

\para{Implementation} We implement \sysname~\cite{artifact} as a client library and a server in about 3k lines of
Python, with about 12k lines of Python, Triton, and CUDA for the canonical function's kernels and model code on NVIDIA GPUs. The server runs the
function on one GPU or on several by layer placement, keeps certified KV caches in a Merkle-authenticated store, and
uses stock vLLM as the drafter (\cref{sec:owner-strategies}). We use Ed25519~\cite{bernstein2012ed25519} for
statements, BLS threshold signatures~\cite{boneh2004bls} for binding messages, and SHA-256 for the Merkle tree. A
second implementation, written from the specification in 0.9k lines of PyTorch, runs on CPUs, on four AMD GPUs, and
on the GPU of an Apple M5 Max laptop.

\para{Baselines and workloads} All baselines run as released, except for the memory settings that LLM-42 and
SGLang deterministic need on the L4. In the one-request timing of \cref{fig:cost}, SGLang's prefix cache is off,
since that timing repeats one prompt.
workloads are the eight of LLM-42's evaluation, six synthetic ones with fixed prompt and output lengths and traces
of ShareGPT conversations~\cite{sharegpt} and of arXiv papers to summarize~\cite{cohan2018arxiv}, and multi-step
agent sessions; accuracy uses MMLU~\cite{hendrycks2021mmlu}, GSM8K~\cite{cobbe2021gsm8k}, and
BFCL~\cite{patil2025bfcl}.

\subsection{Exactness}\label{app:exactness}

\Cref{tab:bitwise-counts} reports the exact row and sequence counts behind \cref{tab:bitwise-systems}. In addition to the cells in
\cref{tab:bitwise-models}, the canonical function matches the H100's logits bit for bit on AMD MI300X (Llama-3.1-8B, Qwen3-8B,
Qwen3-30B-A3B), MI325X (Qwen3-8B, Qwen2.5-72B), and MI355X (Qwen2.5-7B) across all 2,048 of 2,048 compared rows per cell. At 64k and
128k contexts, H100, B200, and L4 GPUs also match on all 176 of 176 greedy continuations and 8 of 8 KV-cache Merkle roots, and Gemma-3's
sliding-window attention matches bit for bit between H100 and B200 across all 523,264 of 523,264 rows.

We fuzzed both implementations on H100, L4, MI350X, and a CPU. The inputs include
the longest session the function accepts (130,816 positions), random and repeated tokens, special and untrained
embedding rows, and inputs searched to maximize activations, score spread, and argmax near-ties. On three models, no
logit row differs between any pair of implementations and GPUs, over 50,213--56,512 rows per pair. Every token id of
the eight models, 1,412,736 one-token prompts in all, gives the same logits on the fast path (H100, L4) and on the
reference (MI350X). Kernel tests at the bounds of \cref{app:spec-bounds} compare 2.1 billion outputs on the H100 and
1.8 billion on the L4, with no mismatch. In our deployments, all 74,381 certified steps (306 runs)
matched their regeneration at batch 1.

\begin{table}[t]
  {\small
\begin{tabular*}{\columnwidth}{@{\extracolsep{\fill}}lccccc@{}}
\toprule
 & L4 & H100 & B200 & MI350X & M5 Max \\
\midrule
Llama-3.1-8B & \yes & \yes & \yes & \yes & \yes \\
Qwen3-8B & \yes & \yes & \yes & \yes & \yes \\
Qwen2.5-7B & \yes & \yes & \yes & \yes & \yes \\
Qwen2.5-32B & \yes & \yes & \yes & \yes & OOM \\
Qwen2.5-72B &  & \yes & \yes & \yes & OOM \\
Qwen3-30B-A3B & \yes & \yes & \yes & \yes &  \\
Gemma-3-12B &  & \yes & \yes & \yes & \yes \\
Gemma-3-4B & \yes & \yes & \yes & \yes & \yes \\
\bottomrule
\end{tabular*}
\par}
  \caption{Bitwise agreement of the canonical function across models and GPU architectures: \yes\ indicates logits bitwise identical to the H100; blank cells were
    not tested; OOM indicates that the bf16 weights exceed the M5 Max's 64\,GiB memory.}
  \label{tab:bitwise-models}
\end{table}

\begin{table}[t]
  {\footnotesize\setlength{\tabcolsep}{1pt}
\begin{tabular*}{\columnwidth}{@{\extracolsep{\fill}}lcccc@{}}
\toprule
 & batching & chunk & tensor & H100 \\
 &  & budget & parallel & vs L4 \\
\midrule
vLLM batch-inv. & 12{,}288/12{,}288 & 0/2{,}640 & 43/1{,}424 & 0/1{,}994 \\
SGLang det. & 8{,}176/8{,}176 & 4{,}088/4{,}088 & 17/1{,}341 & 0/2{,}114 \\
LLM-42 (seq.) & 128/128 & 16/16 & 12/64 & 12/64$^\dagger$ \\
REE (seq.) & n/a & n/a & n/a & 20/20 \\
\midrule
\sysname & 4{,}096/4{,}096 & 2{,}048/2{,}048 & 32{,}768/32{,}768 & 16{,}384/16{,}384 \\
\bottomrule
\end{tabular*}
\par}
  \caption{Exact comparison counts corresponding to \cref{tab:bitwise-systems} (matching rows out of total rows compared). Each row corresponds to the logit vector at one token
    position; for SGLang and tensor-parallel vLLM, which expose only token log-probabilities, we
    compare those values, and for LLM-42 and REE we compare full generated token sequences (seq.). $^\dagger$Run with an L4
    memory-fraction flag.}
  \label{tab:bitwise-counts}
\end{table}

Executing all operations on its integrated GPU, an Apple M5 Max produces logit rows identical to the H100, L4,
B200, and MI300X on Llama-3.1-8B and Qwen3-8B at 1k and 8k contexts (2,048 of 2,048 rows per cell), as well as identical tokens across 12
multi-token generation steps per model. It also
matches the H100, L4, and B200 on Qwen2.5-7B, Gemma-3-4B, and Gemma-3-12B at 1k (no L4 reference exists for
Gemma-3-12B).
 Its integer-emulated scalar exponential and MLP activation functions
match the reference across all $2^{32}$ binary32 inputs, its Gumbel noise generator matches across all $2^{32}$ hash inputs, and per-operation Metal
dispatch logs confirm that no arithmetic executes on the CPU. An Apple M1 Ultra that executes the scalar floating-point steps on
its CPU likewise matches every tested GPU across these models, Gemma-3, and Qwen3-30B-A3B.

\Cref{tab:accuracy} reports the number of changed benchmark answers per model relative to Hugging Face fp32.

\begin{table}[t]
  \centering\small
  \setlength{\tabcolsep}{4pt}
  \begin{tabular}{@{}llccc@{}}
    \toprule
    Model                          & Function  & MMLU    & GSM8K  & BFCL  \\
    \midrule
    \multirow{2}{*}{Qwen2.5-7B}    & Canonical & 0/1500  & 0/400  & 0/400 \\
                                   & vLLM bf16 & 10/1500 & 13/400 & 3/400 \\
    \multirow{2}{*}{Qwen2.5-32B}   & Canonical & 0/1500  & 0/400  & 0/400 \\
                                   & vLLM bf16 & 3/1500  & 10/400 & 2/400 \\
    \multirow{2}{*}{Qwen2.5-72B}   & Canonical & 0/1000  & 0/200  & 0/200 \\
                                   & vLLM bf16 & 3/1000  & 3/200  & 2/200 \\
    \multirow{2}{*}{Llama-3.1-8B}  & Canonical & 0/1000  & 0/200  & 0/200 \\
                                   & vLLM bf16 & 13/1000 & 14/200 & 1/200 \\
    \multirow{2}{*}{Qwen3-8B}      & Canonical & 0/1000  & 0/200  & 0/200 \\
                                   & vLLM bf16 & 6/1000  & 12/200 & 1/200 \\
    \multirow{2}{*}{Qwen3-30B-A3B} & Canonical & 2/1000  & 0/200  & 0/200 \\
                                   & vLLM bf16 & 14/1000 & 5/200  & 2/200 \\
    Gemma-3-12B                    & Canonical & 0/1000  & 0/200  & 0/200 \\
    Gemma-3-4B                     & Canonical & 0/1000  & 0/200  & 0/200 \\
    \bottomrule
  \end{tabular}
  \caption{Changed final answers compared to Hugging Face fp32 (counting any change in the selected option on MMLU, numerical answer on GSM8K, or tool call on BFCL, regardless of task correctness). For Llama-3.1-8B, the reported vLLM bf16 row is the first of two identical runs; the second run changes
    11/1000, 16/200, and 1/200 answers.}
  \label{tab:accuracy}
\end{table}

\subsection{The Cost of Exactness}\label{app:cost}

\begin{figure}[t]
  \centering
  \includegraphics[width=\figw]{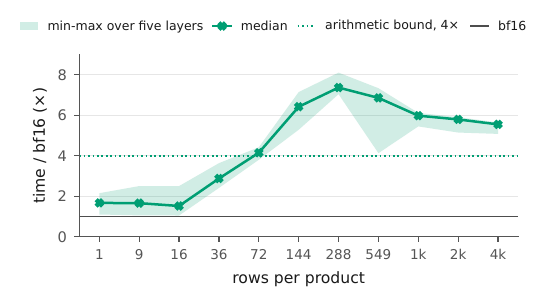}
  \caption{Runtime ratio of the canonical function's exact linear layers relative to bf16 on an H100 across the five linear layer shapes of Llama-3.1-8B,
    plotted as a function of the number of token rows processed per call.}
  \label{fig:micro}
\end{figure}

For matrix multiplications of 1k rows or more, an exact linear layer takes 5.1--6.1$\times$ as long as its bf16 counterpart (compared to a 4$\times$ theoretical arithmetic bound), whereas for the small row counts of single-request decoding it takes at most 2.5$\times$ (\cref{fig:micro}).

On Qwen3-8B, REE's reproducible fp32 mode changes 6 of 285 MMLU answers (2.1\%) relative to Hugging Face fp32 (\cref{tab:accuracy} reports the corresponding counts for the canonical function). REE's int8 mode, which uses int8 tensor cores,
supports only Qwen3 at batch size 1: while it maintains bitwise agreement between H100 and L4 up to 16k context and decodes at 2.7$\times$
stock vLLM latency on an H100, its time to first token is 5--22$\times$ higher than stock (reaching 77\,s at 32k context) and it changes 24 of the 285 MMLU answers
(8.4\%), though overall accuracy remains similar (70.9\% versus 70.5\%).

With one request at a time at 8k on an
H100, vLLM batch-invariant decodes at 3.30$\times$ stock (\cref{fig:cost}a). On an L4, \sysexact is the fastest
deterministic engine at every prompt length, at 1.18--1.25$\times$ stock, against 1.25--1.31$\times$ for vLLM
batch-invariant and 1.27--1.37$\times$ for SGLang deterministic, and REE runs out of memory from 4k. To the first
token at 8k, SGLang deterministic takes 1.23$\times$ stock on the H100 and 1.27$\times$ on the L4
(\cref{fig:cost}b). Offline, vLLM batch-invariant is 1.21--1.67$\times$ below stock on an H100; on an L4 it is
1.07--1.17$\times$ below, and SGLang deterministic 1.5--1.9$\times$ (\cref{fig:offline}). Offline, on an L4, \sysexact is 2.0--2.4$\times$ below stock on the fixed-length workloads and 4.9--7.9$\times$ below on arXiv and ShareGPT, where the L4's memory holds few exact KV caches at once.
REE, which processes one
request at a time, is 24--64$\times$ slower than stock vLLM on the L4, where it runs out of memory on arXiv and on
4k in, 512 out.

\Cref{tab:executor-latency} gives the step latency at the executor alone, on one
provider, where \cref{tab:owner-latency} gives the latency that a client sees. At the executor, on two H100s and after a
session's first step, \sysdraft takes 1.04--1.10$\times$ stock per step across the context and session pairs we measured,
from 8k to 128k, against 1.40--1.76$\times$ for \sysexact. On an H100, \sysdraft cuts \sysexact's step latency by 26--40\% for 1.24--1.51$\times$ as
much GPU time per token; on an L4 it buys less, 11--12\% for 1.79--1.83$\times$, since \sysexact there is already
close to stock (1.21$\times$). With one session, the drafter and the check can share one H100, at 1.32$\times$ stock at 8k, ahead of \sysexact on the same GPU. With eight sessions the shared GPU saturates, at 2.08$\times$ against 1.56$\times$ for \sysexact.

\Cref{tab:client-seconds} gives the absolute latencies behind \cref{tab:owner-latency}, and
those of each session's first step. The first step prefills the whole context exactly. It takes 2.3--2.6$\times$
stock at 8k and 11$\times$ at 128k. Drafting does not shorten it, since the first drafted token waits for the exact
prefill. With eight sessions, drafting helps, because first steps queue behind each other's prefills (3.6$\times$
stock against 5.2$\times$ at 8k). On later steps, \sysdraft's first checked token arrives 0.16--0.39\,s after the
request, against 0.02--0.13\,s for stock. The check rolls back a draft 1 to 2 times per 200-token step, and the
drafter generates 3--6\% more tokens than are certified.

\begin{table}[t]
  \centering\footnotesize
  \setlength{\tabcolsep}{3pt}
  \begin{tabular*}{\columnwidth}{@{\extracolsep{\fill}}lrrrrrr@{}}
    \toprule
            & \multicolumn{3}{c}{First step} & \multicolumn{3}{c}{Later steps} \\
    \cmidrule(lr){2-4}\cmidrule(l){5-7}
    Context & stock & \colexact & \coldraft & stock & \colexact & \coldraft \\
    \midrule
    8k              & 1.57 & 4.01 & 3.55 & 1.37 & 2.09 & 1.59 \\
    32k             & 2.79 & 15.1 & 14.4 & 1.61 & 2.56 & 1.84 \\
    64k             & 5.22 & 42.4 & 41.4 & 1.92 & 3.15 & 2.12 \\
    128k            & 12.3 & 136  & 135  & 2.49 & 4.43 & 2.98 \\
    8k $\times 8$   & 3.49 & 18.0 & 12.5 & 1.91 & 3.51 & 2.37 \\
    32k $\times 8$  & 13.0 & 97.1 & 59.6 & 3.68 & 7.00 & 4.09 \\
    \bottomrule
  \end{tabular*}
  \caption{Median latency in seconds from request to certificate on Llama-3.1-8B, for each session's first step and
    for later 200-token steps, on the deployment of \cref{tab:owner-latency}. $\times 8$: eight sessions per client.
    On later steps, p99 is at most 20\% above the median.}
  \label{tab:client-seconds}
\end{table}

\begin{table}[t]
  {\small
\begin{tabular*}{\columnwidth}{@{\extracolsep{\fill}}llcc@{}}
\toprule
GPU & Context, sessions & \colexact & \coldraft \\
\midrule
\multicolumn{4}{@{}l}{\textit{Drafter and verifier on two GPUs}} \\
H100 & 8k, 1 & 1.40 & 1.04 \\
 & 8k, 16 & 1.61 & 1.05 \\
 & 32k, 1 & 1.49 & 1.07 \\
 & 32k, 8 & 1.74 & 1.05 \\
 & 64k, 1 & 1.56 & 1.10 \\
 & 64k, 4 & 1.76 & 1.07 \\
 & 128k, 1 & 1.63 & 1.10 \\
 & 128k, 2 & 1.75 & 1.08 \\
L4 & 8k, 1 & 1.21 & 1.07 \\
 & 8k, 2 & 1.22 & 1.08 \\
\midrule
\multicolumn{4}{@{}l}{\textit{Drafter and verifier sharing one GPU}} \\
H100 & 8k, 1 & 1.43 & 1.32 \\
 & 8k, 8 & 1.56 & 2.08 \\
 & 32k, 1 & 1.52 & 1.36 \\
 & 32k, 2 & 1.59 & 1.60 \\
\bottomrule
\end{tabular*}
\par}
  \caption{Executor step latency on Llama-3.1-8B, normalized to stock vLLM on the same GPU, across context lengths
    and concurrent sessions. In the shared-GPU row, \sysexact, \sysdraft, and
    stock vLLM execute on a single H100.}
  \label{tab:executor-latency}
\end{table}

\subsection{The Cost of a Verified Step}\label{app:verified}

\begin{figure}[t]
  \centering
  \includegraphics[width=\figw]{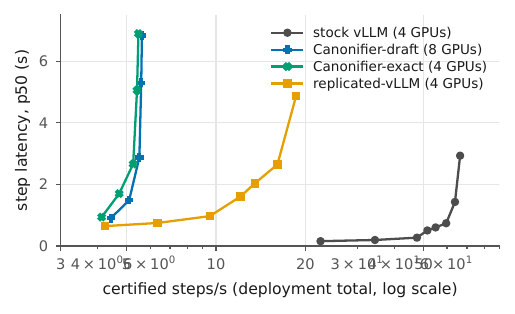}
  \caption{Step latency against throughput on agent steps that append 2,048 tokens and generate at most 32:
    Llama-3.1-8B, four servers with two H100s each in two US regions at $(f,u) = (1,1)$.}
  \label{fig:agent-steps}
\end{figure}

\begin{figure}[t]
  \centering
  \includegraphics[width=\figw]{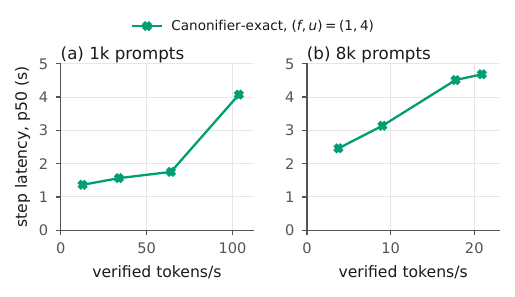}
  \caption{Step latency against throughput: ten servers (4 H100 and 6 L4) in three regions on GCP and AWS at
    $(f,u) = (1,4)$, with (a) 1k- and (b) 8k-token prompts.}
  \label{fig:ten-server}
\end{figure}

\Cref{fig:ten-server} runs \sysexact on ten servers mixing 4 H100s and 6 L4s, in three
regions at $(f,u) = (1,4)$, on 1k- and 8k-token prompts with steps of at most 32 tokens. It peaks at 103.7 verified
tokens/s with 1k-token prompts and at 20.9 with 8k-token prompts. At the two lowest loads, a step takes 0.82\,s at
the median when its executor is an H100 and 2.22\,s when it is an L4. Every certified token equals an independent
exact regeneration (77,108 steps across four models, 0 mismatches), and every accepted session completes.

\begin{figure}[t]
  \centering
  \includegraphics[width=\figw]{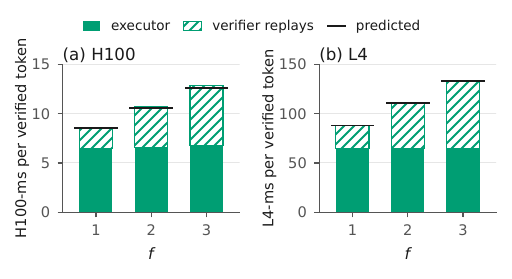}
  \caption{GPU time per verified token versus $f$ on 10 of the servers of \cref{fig:scaling-n} (Llama-3.1-8B at 1k,
    \sysexact executors), decomposed into executor generation and verifier replay. The line shows the linear projection from
    $f = 1$ plus one verifier replay per increment in $f$.}
  \label{fig:scaling-f}
\end{figure}

\Cref{tab:deployment-full} summarizes the end-to-end deployment configurations not shown in \cref{sec:eval-committee}, covering longer contexts, additional
models, and closed-loop agent sessions. At 32k and 128k, its steps return at most 32 tokens, so each session's exact first
step dominates the cost per token. After the first step, a 200-token step at 128k takes 1.78$\times$ stock with
\sysexact and 1.20$\times$ with \sysdraft (\cref{tab:client-seconds}).
\Cref{tab:pools} details the four-server GPU-mix pools, and \cref{tab:scaling} lists all data points behind
\cref{fig:scaling-n,fig:scaling-f}.

\begin{table*}[t]
  \centering\small\setlength{\tabcolsep}{3pt}
  \begin{tabular}{@{}lllcllcc@{}}
    \toprule
    Deployment & Model         & $(f,u)$ & Context & Load               & Step p50 / p99 (s) & Tokens/s                & GPU-ms/token \\
    \midrule
    10 servers & Llama-3.1-8B  & $(2,3)$ & 1k      & open               & 2.05 / 6.74        & at least 49.0           & --           \\
    10 servers & Llama-3.1-8B  & $(3,3)$ & 1k      & open               & 2.07 / 6.73        & at least 41.0           & --           \\
    10 servers & Llama-3.1-8B  & $(1,4)$ & 1k      & agent sessions     & 1.61 / 11.0        & 23.0                    & 435          \\
    10 servers & Llama-3.1-8B  & $(2,3)$ & 1k      & agent sessions     & 2.75 / 13.4        & 19.7                    & 508          \\
    10 servers & Llama-3.1-8B  & $(3,3)$ & 1k      & agent sessions     & 2.83 / 16.1        & 18.9                    & 529          \\
    10 servers & Qwen3-8B      & $(1,4)$ & 8k      & open               & 2.55 / 30.1$^\ast$ & at least 19.6           & at most 509  \\
    4 H100     & Llama-3.1-8B  & $(1,1)$ & 32k     & open               & 1.00 / 56.3        & 2.25                    & 1{,}776      \\
    4 H100     & Llama-3.1-8B  & $(2,0)$ & 32k     & open               & 1.05 / 56.1        & at least 0.55$^\dagger$ & --           \\
    4 H100     & Llama-3.1-8B  & $(1,1)$ & 128k    & open               & 1.8 / 141$^\S$     & 0.54                    & 7{,}449      \\
    4 H100     & Gemma-3-12B   & $(1,1)$ & 1k      & open               & 5.24 / 15.7        & 11.2                    & 356          \\
    4 H100     & Gemma-3-12B   & $(1,1)$ & 8k      & open               & 6.00 / 40.0        & 3.57                    & --           \\
    4 H100     & Qwen3-30B-A3B & $(1,1)$ & 1k      & open               & 1.04 / 4.00        & 16.4                    & --           \\
    4 H100     & Qwen3-30B-A3B & $(1,1)$ & 8k      & open               & 1.21 / 15.2        & 8.83                    & --           \\
    \bottomrule
  \end{tabular}
  \caption{Additional end-to-end deployment configurations of \sysname. \emph{10 servers}: 4 H100 and 6 L4 in three regions
    (\cref{fig:ten-server}); \emph{4 H100}: four H100 servers in the same three regions.
    $f$ and $u$ denote the Byzantine and total fault bounds (\cref{sec:model}). Open-loop runs submit sessions at a fixed arrival rate;
    closed-loop runs maintain a fixed number of concurrent sessions; agent-session runs maintain 12 concurrent sessions with 1\,s client think time between steps. Step latency is measured at
    the lowest offered load, and ``at least'' indicates configurations that had not yet saturated at the highest offered load. GPU-ms/token multiplies total
    committee GPUs by wall time per verified token (\cref{tab:scaling} breaks down GPU time by hardware
    type). $^\dagger$Measured at the lowest offered load only, as this run disabled admission control and
    incurred re-queries at higher loads. $^\S$Measured after each session's initial step, which takes a median of 301\,s. $^\ast$Median across the two
    runs placed entirely in the three primary regions; the third run placed one L4 in Seoul and achieved the same median latency.}
  \label{tab:deployment-full}
\end{table*}

On 8k-token prompts, tail latency is dominated by each session's initial step, which must execute an exact prefill over the full 8k
prompt at both the executor and the verifiers. At the lowest offered load, initial steps take a median of 21.4\,s
compared to 1.9\,s for subsequent steps, and account for all 27 steps above the 95th percentile.

At 1k context, executor token generation and one verifier replay account for 31--52\% of end-to-end step latency, while WAN transmission and client relay
account for under 5\%; the remaining time is spent waiting for GPU locks, fetching KV blocks, prefilling new inputs, and hashing KV Merkle leaves. With an H100
executor, median step latency is 0.72\,s when paired with an H100 verifier versus 1.34\,s when paired with an L4 verifier.

When the client runs in \texttt{us-central1} (the default placement), minimum binding round-trip latencies to the
servers, including server-side disk \texttt{fsync}, are 2--8\,ms within the same region, 20--44\,ms to eastern North America, and
105--117\,ms to Europe; in the remaining runs the client ran in \texttt{us-west1}.

While \cref{fig:amber} benchmarks KV fetching and replay between a single pair of regions, in the three-region four-H100 deployment a server joining a session replays the certified history faster than fetching the KV cache over the WAN: local replay takes 18.4\,s at 32k context versus median cross-region fetch times of 77--113\,s,
and 152--155\,s at 128k context versus 174--543\,s for fetching. Across 5 fault-injection runs, every corrupted KV block was caught by Merkle verification and re-fetched from another signer.
Within one data center, fetching the certified KV cache already wins at 8k: 1.09\,s against
1.35\,s for replay (\cref{fig:amber}).

\Cref{fig:scaling-f} shows the GPU time per verified token against $f$ (\cref{claim:scalingf}).
With 8k-token prompts, each added verifier adds 11.4\,ms of H100 time and 148\,ms of L4 time per verified token.

\begin{table*}[t]
  \centering\small\setlength{\tabcolsep}{3pt}
  \begin{tabular}{@{}llcccc@{}}
    \toprule
    Servers, $(f,u)$                 & Ctx & Tok/s         & p50 (s)  & H100-ms/tok & L4-ms/tok   \\
    \midrule
    5, $(1,1)$                       & 1k  & 28.9          & 2.64     & 8.76 (2.12) & 88.5 (22.9) \\
    5, $(1,1)$                       & 8k  & 4.68          & 3.26     & 27.7 (11.2) & 340 (144)   \\
    10, $(1,4)$                      & 1k  & 57.6          & 2.75     & 8.56 (2.03) & 88.0 (22.7) \\
    10, $(1,4)$                      & 8k  & 9.20          & 3.83     & 28.2 (11.4) & 349 (148)   \\
    15, $(1,6)$                      & 1k  & 86.7          & 2.83     & 8.93 (2.04) & 86.9 (22.4) \\
    10, $(2,3)$                      & 1k  & 38.2          & 3.28     & 10.7 (4.07) & 111 (45.8)  \\
    10, $(2,3)$                      & 8k  & 5.39          & 4.43$^*$ & 39.8 (22.8) & 487 (289)   \\
    10, $(3,3)$                      & 1k  & 28.1          & 3.55     & 12.9 (6.08) & 133 (68.7)  \\
    10, $(3,3)$                      & 8k  & 3.75          & 4.21$^*$ & 51.2 (34.4) & 641 (441)   \\
    \midrule
    10, $(1,4)$, client-chosen teams & 1k  & at least 99.1 & 1.95     & 11.8 (5.18) & 64.6 (0)    \\
    10, $(1,4)$, client-chosen teams & 8k  & at least 19.1 & 2.45     & 44.8 (28.2) & 199 (0)     \\
    \bottomrule
  \end{tabular}
  \caption{Detailed scaling measurements corresponding to \cref{fig:scaling-n,fig:scaling-f} (the 15-server pool was evaluated at 1k context only). Tok/s reports peak throughput across the load ramp (or ``at least'' when the pool had not yet saturated at the highest offered load); p50 step latency and per-GPU-type busy time are measured at the lowest offered load, where all
    configurations complete with zero re-queries and zero rejected sessions; values in parentheses show the verifier replay portion. Under uniform rotation, H100s serve 41\% of
    executor assignments and 40\% of each verifier slot, whereas under client-chosen teams all verifier roles are assigned to H100s.
    $^*$At this load, 22\% and 40\% of arriving sessions queued briefly for client-side admission, with zero dropped sessions
    and zero re-queries.}
  \label{tab:scaling}
\end{table*}

\subsection{Behavior under Faults}\label{app:faults}

Each fault kind of \cref{fig:faults} ran three times, with 48 sessions and 180 certified steps per run. Pooled over
the three runs, the affected steps number 3 for an executor crash, 25 for a verifier crash, 8 for a straggler, 109
for a region loss, 57 for a wrong token, 42 for a wrong KV root, and 39 for a false \offkey. No step was delayed by
either equivocation. With $f+1$ colluding servers, two steps were delayed, both in one run. Each dot is the median of
the affected steps, its whisker the slowest, and the open marker the median of the unaffected steps.

In the four-H100 deployment, an
executor crash at 32k and 128k contexts is detected via connection drop within 0.02\,s; the replacement server replays the session's
certified chain in 28.2\,s and 170.4\,s, completing the affected step in 57.7\,s and 315.3\,s, respectively.
How long the client waits for a straggler is the deployment's choice; a shorter wait costs extra
computations when a slow correct server misses the deadline.

\Cref{tab:audit} breaks down the runtime of third-party auditing on commodity hardware without server GPUs, measured on
an Apple M5 Max laptop (18 CPU cores, 64\,GiB unified memory). The judge audits a certified step at 8k in 820.8\,s by replaying the
session's chain, and in 20.7\,s from the previous KV cache, which it had rebuilt from the chain and checked against
the certified root.
On the two 8k-context audit benchmarks, executing the judge on the laptop's CPU is 1.6$\times$
and 2.2$\times$ faster than running the integer matrix products on its integrated GPU. Each reported value is the median of
three end-to-end runs from on-disk evidence to final verdict, including loading and decomposing the bf16 weights of
Llama-3.1-8B from a warm OS page cache. Each audited valid step is the third step of its session, adding 32--61 new input tokens and
generating 12--16 output tokens. Verifying Ed25519 signatures, BLS threshold shares, and Gumbel noise derivation takes at most 0.026\,s, so audit time is dominated by
canonical re-execution and KV state preparation. Full chain replay re-executes the session from step 0 and verifies every
intermediate Merkle root, requiring less than 100\,KB of audit evidence. Auditing from the prior step's KV cache first validates every
block against P\textsubscript{KV} and the Merkle root committed in $\sigma$ before re-executing the target step; the serialized KV cache accounts for
nearly all of the evidence size, and at 32k context reading it from disk takes the remaining 8.8\,s of wall time. In these experiments, the laptop reconstructed the prior KV cache locally from the chain before running the single-step audit. The conviction row audits a corrupted-token fault on a session's initial step (1,126 prompt tokens), where the judge executes the step twice.

Across the 14 steps exported from eight deployment runs, every input matches its hash in the
binding message signed by $\sigma$, and all 35 signed statements and threshold share sets verify.

\begin{table}[t]
  \centering\small\setlength{\tabcolsep}{2pt}
  \begin{tabular}{@{}llrrrrrrr@{}}
    \toprule
    Audit             & Ctx & Total & Sig.  & KV   & Re-ex. & Wts  & Mem  & Evid.     \\
    \midrule
    From KV           & 1k  & 12.6  & 0.018 & 0.19 & 6.4    & 5.7  & 40.4 & 241.4\,MB \\
                      & 8k  & 20.7  & 0.021 & 1.31 & 12.6   & 5.7  & 44.3 & 1.66\,GB  \\
                      & 32k & 49.2  & 0.026 & 5.69 & 27.6   & 6.7  & 58.3 & 6.55\,GB  \\
    Replay            & 1k  & 97.4  & 0.018 & 0.12 & 90.5   & 6.5  & 40.3 & 45.3\,KB  \\
                      & 8k  & 820.8 & 0.021 & 0.61 & 813.8  & 6.2  & 46.2 & 96.7\,KB  \\
    Conviction$^\ast$ & 1k  & 195.9 & 0.017 & 0.28 & 183.5  & 11.8 & 40.5 & 59.8\,KB  \\
    \bottomrule
  \end{tabular}
  \caption{Third-party audit latency on the CPU of an Apple M5 Max laptop (Llama-3.1-8B), starting from a validated prior KV cache, replaying
    the full session chain, or convicting a faulty signer. Columns report wall time in seconds (Total, signature and $\sigma$ verification Sig., KV hashing and P\textsubscript{KV} validation KV, canonical re-execution Re-ex., and weight preparation Wts), peak resident memory in GB (Mem), and on-disk evidence size excluding model weights (Evid.).
    $^\ast$Faulty initial step (full 1,126-token prompt executed twice).}
  \label{tab:audit}
\end{table}

\end{document}